\documentclass[aps,prd,reprint,superscriptaddress,nofootinbib,longbibliography,floatfix,showkeys]{revtex4-2}

\usepackage[T1]{fontenc}
\usepackage{lmodern}
\usepackage{microtype}
\usepackage{amsmath,amssymb,mathtools,bm}
\usepackage{booktabs,array,dcolumn}
\usepackage{graphicx}
\usepackage{ifpdf}
\ifpdf
  \usepackage{epstopdf}
\fi
\usepackage{capt-of}
\graphicspath{{figures/}}
\usepackage{xcolor}
\usepackage{hyperref}
\usepackage{orcidlink}
\usepackage[nameinlink,noabbrev]{cleveref}
\usepackage{url}
\hypersetup{
  colorlinks=true,
  linktoc=page,
  linkcolor=blue!55!black,
  citecolor=blue!55!black,
  urlcolor=blue!55!black,
  pdfauthor={M. A. Rbah, S. Saoud, E. H. Saidi, R. Ahl Laamara, Rajae Sammani},
  pdftitle={Species-Scale Control of Holographic Entanglement and an Island Calculations},
  pdfsubject={Holographic entanglement, Kaluza--Klein species scales, dimensional reduction, and a near-horizon island proxy},
  pdfkeywords={holographic entanglement entropy, species scale, Kaluza--Klein tower, Einstein--Maxwell--dilaton gravity, BTZ, Page curve}
}

\makeatletter
\renewcommand{\frontmatter@abstractheading}{%
  \begingroup\centering\large\bfseries\abstractname\par\endgroup
}
\makeatother

\newcommand{\dd}{\mathop{}\!\mathrm{d}}

\newcommand{\AdS}{\mathrm{AdS}}

\newcommand{\cO}{\mathcal{O}}

\begin{document}

\title{Species-Scale Control of Holographic Entanglement and an Island Calculations}
\author{M. A. Rbah\,\orcidlink{0009-0007-1506-7928}}
\email{Mohamedamin_rbah@um5.ac.ma}
\affiliation{LPHE-Modeling and Simulation, Faculty of Sciences, Mohammed V University in Rabat, Rabat, Morocco.}
\affiliation{Centre of Physics and Mathematics, CPM, Faculty of Sciences, Mohammed V University in Rabat, Rabat, Morocco.}

\author{S. Saoud\,\orcidlink{0009-0009-8165-0534}}
\email{soulaimane_saoud@um5.ac.ma}
\affiliation{LPHE-Modeling and Simulation, Faculty of Sciences, Mohammed V University in Rabat, Rabat, Morocco.}
\affiliation{Centre of Physics and Mathematics, CPM, Faculty of Sciences, Mohammed V University in Rabat, Rabat, Morocco.}
\author{Rajae Sammani\,\orcidlink{0009-0001-8575-4025}}
\affiliation{Centre of Physics and Mathematics, CPM, Faculty of Sciences, Mohammed V University in Rabat, Rabat, Morocco.}
\affiliation{Department of Mathematics and Statistics, University of Ottawa, Ottawa, Ontario, Canada.}

\author{E. H. Saidi\,\orcidlink{0000-0003-4039-6700}}
\affiliation{LPHE-Modeling and Simulation, Faculty of Sciences, Mohammed V University in Rabat, Rabat, Morocco.}
\affiliation{Centre of Physics and Mathematics, CPM, Faculty of Sciences, Mohammed V University in Rabat, Rabat, Morocco.}
\affiliation{College of Physical and Chemical Sciences, Hassan II Academy of Sciences and Technology, Rabat, Morocco.}

\author{R. Ahl Laamara\,\orcidlink{0000-0001-8410-9983}}
\affiliation{LPHE-Modeling and Simulation, Faculty of Sciences, Mohammed V University in Rabat, Rabat, Morocco.}
\affiliation{Centre of Physics and Mathematics, CPM, Faculty of Sciences, Mohammed V University in Rabat, Rabat, Morocco.}

\begin{abstract}
We formulate an observable-dependent criterion for assessing species-scale control of holographic entropy in compactified gravity. The criterion minimizes the ratio of the self-consistent local species cutoff to an invariant geometric resolution scale over the complete extremal surface. For the uplifted Einstein–Maxwell–dilaton background, the reference Kaluza–Klein count follows the seven-dimensional Weyl law ($p=7$), with asymptotic growth $N_7(\Lambda,r)\propto\Lambda^7$ at fixed radius. We compare this count with a conditional five-dimensional tower model and map the resulting radial hierarchy boundaries to restrictions on strip widths and mutual-information transitions. Fixed-radius BTZ and scalar-sourced AdS$_3$ examples show how running physical scales generate such restrictions. We also prove that the parent and reduced classical entropy functionals agree profile by profile in Einstein frame within the static wrapped symmetric sector. The semiclassical extension distinguishes KK resolution from loss of species-scale control and identifies the tower contributions and local counterterms required for generalized-entropy matching. For a specified heavy scalar KK tower, we compute the contribution of a local curvature-squared term to the first-order shift of the mutual-information transition. Within a specified stationary-bath approximation, we derive the leading charge dependence of a formal Page time at fixed horizon radius and test the species hierarchy on a near-horizon proxy for an island endpoint.
\end{abstract}
\keywords{holographic entanglement entropy, quantum extremal surfaces, Page curve, species scale, Kaluza--Klein towers, Einstein--Maxwell--dilaton gravity}

\maketitle
\tableofcontents

\section{Introduction}
\label{sec:introduction}

Holographic entanglement turns a nonlocal quantum observable into a geometric problem in the bulk \cite{Maldacena:1997re}. For a static semiclassical state, the leading entropy of a boundary region $A$ is determined by a codimension-two extremal surface $\gamma_A$,
\begin{equation}
S(A)=\frac{\operatorname{Area}(\gamma_A)}{4G_D},\qquad
\partial\gamma_A=\partial A,\qquad
\gamma_A\sim A,
\label{eq:RT}
\end{equation}
with the last relation denoting the homology condition \cite{Ryu:2006bv,Ryu:2006ef}. HRT, the gravitational replica construction, FLM, and quantum extremal surfaces extend this statement to covariant and semiclassical settings \cite{Hubeny:2007xt,Lewkowycz:2013nqa,Faulkner:2013ana,Engelhardt:2014gca}; see also Ref.~\cite{Rangamani:2016dms}. In each formulation, the entropy functional is meaningful only to the extent that the bulk description used to evaluate it remains under control throughout the region probed by the saddle.

Compactification makes this control condition nontrivial. A modulus that varies along the bulk radial direction can change an internal length scale and bring a tower of Kaluza--Klein, string, or brane states below the local resolution scale. The resulting proliferation of light degrees of freedom lowers the gravitational cutoff from the Planck scale toward the species scale. Recent analyses of amplitudes and graviton loops, higher-derivative EFT expansions, worldsheet and decompactification limits, and black-hole thermodynamics all support the distinction between the mass scale of the lightest tower and the lower quantum-gravity cutoff generated by many species \cite{AoufiaBasileLeone:2024,Bedroya:2024,BedroyaMishraWiesner:2025,CaronHuotLi:2025,BentoMelo:2025,CalderonCastellanoHerraez:2025,HerraezLustMasiasScalisi:2025}. For charged black holes with quintessence and a string cloud, the
Swampland Distance Conjecture has been used to relate the Hawking
temperature to the scalar excursion and formulate a modified Hod
bound \cite{Saoud:2026yzj}. The coefficient-level identification of these scales is more delicate; explicit KK threshold calculations show that local tower-enhanced terms depend on the matching prescription even when the parametric hierarchy is preserved \cite{Michinobu:2026}.

The relevant question is whether the complete bulk region entering an RT or QES calculation remains within the domain of validity of the lower-dimensional EFT. Increasing the size of a boundary region drives its extremal surface deeper into the bulk, so a radially decreasing species scale or increasing geometric resolution scale can produce an EFT boundary even while the saddle remains geometrically smooth. EFT control is therefore local and observable dependent.

We realize this idea in the planar three-equal-charge branch of four-dimensional gauged supergravity, which admits an eleven-dimensional $S^7$ uplift \cite{Cvetic:1999xp,Lu:2013ura}. The uplift turns the four-dimensional scalar profile into a physical radial variation of an internal radius. We convert the associated local mass estimate to Einstein-frame energy and separately state the tower-counting assumption. This gives the sequence
\begin{equation}
\begin{aligned}
m_{\rm KK}(r)
&\longrightarrow N(\Lambda,r)
\longrightarrow \Lambda_{\rm sp}(r)\\
&\longrightarrow \mathcal C(r)
\longrightarrow \mathcal C_{\gamma_A}
\longrightarrow r_{\rm EFT}
\longrightarrow \ell_{\rm EFT}
\end{aligned}
\label{eq:newchain}
\end{equation}
that organizes the paper. We minimize the local ratio $\mathcal C=\Lambda_{\rm sp}/\Lambda_{\rm geom}$ over the full extremal surface. Once a radial crossing is found, the RT UV/IR map converts it into a boundary calculability scale. We distinguish passing the unit-ratio benchmark from parametric control and from a completed microscopic entropy calculation.

\begin{figure*}[t]
\centering
\includegraphics[width=\textwidth]{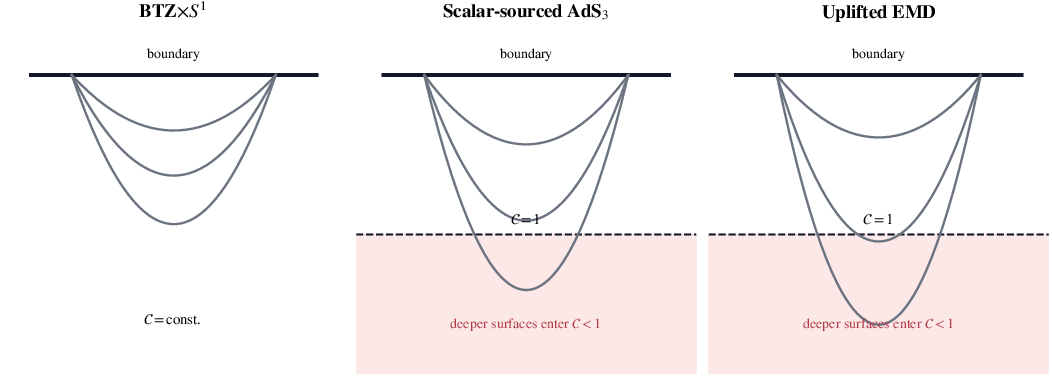}
\caption{Three realizations of the local species criterion. In the uplifted EMD geometry, the assumed KK mass scale and the geometric resolution scale run radially. In fixed-radius $\mathrm{BTZ}\times S^1$, both are constant and no interval-dependent crossing occurs. In the scalar-sourced asymptotically AdS$_3$ test, a prescribed KK species scale is fixed while matter backreaction generates a running geometric scale. The comparison separates the effect of radial physics from the mere fact that larger boundary regions probe deeper bulk surfaces.}
\label{fig:conceptual}
\end{figure*}

The first result is a bulk-to-boundary calculability map. For the EMD uplift, the internal radius scales as $R_5\propto e^{\varphi/(3\sqrt3)}$, while converting its inverse to four-dimensional Einstein-frame energy gives the local estimate $m_{\rm KK}\propto e^{-\varphi/(2\sqrt3)}$. Assuming five-dimensional local KK counting then gives $\Lambda_{\rm sp}\propto e^{-5\varphi/(14\sqrt3)}$. We compare the species scale with curvature, scalar-gradient, warp-gradient, and electric-field scales. For the benchmark $M_4/g=30$, $\kappa=1/2$, and $C_5=1$, the near-horizon control ratio in the five-dimensional model reaches unity at $q/r_h=0.95145$. Above this value only strips whose turning points remain outside the corresponding radial boundary pass the reference test. Mutual information provides an observable-level test and reaches the same benchmark boundary near $q/r_h\simeq1.25175$ for $\ell T=0.15$.

The reference calculation uses the asymptotic Weyl count on the full internal space ($p=7$) \cite{Hormander:1968}. At fixed radius the count grows as $N_7(\Lambda,r)=C_7\mathcal V_7(h)(2L\Lambda)^7$ to leading order. The optical volume $\mathcal V_7(h)$ sets the radial dependence of the four-dimensional species cutoff, $\Lambda_{{\rm sp},7}/g\propto\mathcal V_7(h)^{-1/9}$ (Sec.~\ref{sec:framework}). At the same Planck-to-AdS hierarchy, its thresholds for horizon-skimming strips and mutual information lie at $q/r_h\simeq1.30975$ and $1.73814$, respectively---the corresponding neutral example has a discrete reference in the ABJM spin-2 spectrum.

The lower-dimensional examples test the mechanism responsible for this behavior. BTZ reproduces the exact thermal CFT$_2$ interval entropy, while a fixed spectator circle introduces a genuine KK tower without radial running. The resulting control ratio is constant, so deeper geodesics do not by themselves generate a species crossing. Prescribing the same fixed-circle tower while introducing a scalar deformation of asymptotically AdS$_3$ produces a radial crossing entirely through the running geometric scale. For $L_3\Lambda_{\rm sp}=1.30$, the first horizon-skimming crossing occurs at $az_h=0.64350$. The scalar scan compares solutions with different potential couplings. These examples establish a null/positive pair: depth is what allows an observable to encounter a problematic region, but depth is not itself the cause of EFT breakdown.

Dimensional reduction supplies a second structural test. For a static symmetric codimension-two surface wrapping the compact manifold, the Einstein-frame Weyl factor cancels the volume modulus in the induced determinant. The higher- and lower-dimensional classical entropy functionals therefore agree profile by profile before extremization. Related holographic studies of entanglement across KK compactification provide complementary examples of how lower-dimensional entanglement data encode compact directions \cite{Jones:2016doy,Fujita:2023}. At semiclassical order, matching requires different field content: once the geometric resolution scale exceeds the KK gap, the reduced generalized entropy must include the resolved KK tower rather than the zero mode alone.

A first-order KK calculation also connects this hierarchy test to a quantum entropy observable. For the same fixed-circle probe-scalar spectrum, the AdS-reference-subtracted local curvature-squared entropy term vanishes in BTZ but depends on the geodesic in scalar-deformed AdS$_3$. The resulting nonzero shift of the mutual-information transition demonstrates the sensitivity of the calculated KK threshold to the geometry sampled by the extremal surface (Sec.~\ref{sec:kkgeodesicloop}).

The quantum extension asks whether the island saddle itself remains within the same local species-controlled domain. The hierarchy between $m_{\rm KK}$, $\Lambda_{\rm geom}$, and $\Lambda_{\rm sp}$ separates a zero-mode regime, an intermediate KK-resolved but species-controlled regime, and a species-limited regime. In the five-dimensional benchmark an exterior near-horizon proxy gives $\mathcal R_{\rm KK,QES}>1$ at zero charge with the inverse-radius gap estimate and passes the unit-ratio test for $q/r_h<0.95145$. At fixed $r_h$, $g$, $G_4$, $V_2$, and $c_{\rm rad}$, and assuming stationary two-sided bath branches, the corresponding leading EMD Page time obeys
\begin{equation}
\frac{t_{\rm Page}^{(0)}(q)}{t_{\rm Page}^{(0)}(0)}
=1+\frac{q}{r_h}.
\label{eq:introPageRatio}
\end{equation}
The distinction between saddle geometry and the EFT required to evaluate its generalized entropy also appears in recent work on geometric constraints for island saddles and KK structure in entropy calculations \cite{YuGe:2025,Singh:2025}.

The rest of the paper is organized around these results. Section~\ref{sec:emdframework} presents the EMD uplift, the conditional local tower model, and the radial species-to-geometry ratio. Section~\ref{sec:emdentanglement} turns that local profile into complete-surface bounds for strip entanglement and mutual information. Section~\ref{sec:reductionlowdim} presents the BTZ null test, proves the classical entropy-matching relation under dimensional reduction, and gives the scalar-sourced AdS$_3$ positive test. Section~\ref{sec:quantumextension} develops the three EFT regimes, states the KK-complete generalized-entropy matching problem, and tests a conditional near-horizon island proxy. Section~\ref{sec:discussion} summarizes the conclusions, benchmark dependence, and remaining top-down calculations.

\section{Uplifted EMD geometry and the local species scale}
\label{sec:emdframework}

\subsection{EMD background and eleven-dimensional uplift}
\label{sec:emd}
\label{sec:uplift}

The four-dimensional Einstein-frame EMD action is given by
\begin{multline}
I=\frac{1}{16\pi G_4}\int\dd^4x\sqrt{-g}\Bigg[
R-\frac12(\partial\varphi)^2
-\frac14e^{\varphi/\sqrt3}F_{\mu\nu}F^{\mu\nu}\\
+6g^2\cosh\left(\frac{\varphi}{\sqrt3}\right)\Bigg].
\label{eq:emdaction}
\end{multline}
Here $R$ is the Ricci scalar, $\varphi$ is the dilaton, and $F_{\mu\nu}$ is the gauge-field strength tensor; the AdS vacuum radius is $L=1/g$. This EMD sector and its charged AdS solutions arise from the gauged-supergravity truncation used below \cite{Cvetic:1999xp,Lu:2013ura}. The planar charged solution is
\begin{align}
\dd s_4^2={}&-h^{-3/2}f\,\dd t^2
+h^{3/2}\left(\frac{\dd r^2}{f}
+r^2\dd x^2+r^2\dd y^2\right),
\label{eq:emdmetric}\\
h(r)={}&1+\frac qr,
\nonumber\\
f(r)={}&\frac{g^2(r+q)^3-m}{r},
\label{eq:hf}\\
\varphi(r)={}&\frac{\sqrt3}{2}\log h(r).
\label{eq:scalarprofile}
\end{align}
\begin{equation}
\begin{aligned}
A_t(r)=\sqrt{3qm}\biggl[\frac{1}{r_h+q}
-\frac{1}{r+q}\biggr].
\end{aligned}
\label{eq:scalarAt}
\end{equation}
The condition $f(r_h)=0$ gives
\begin{equation}
m=g^2(r_h+q)^3.
\label{eq:mhor}
\end{equation}
The scalar is canonical and nonincreasing for $q\geq0$,
\begin{equation}
\varphi'(r)=-\frac{\sqrt3q}{2r(r+q)}\leq0,
\label{eq:phiprime}
\end{equation}
with strict inequality for $q>0$; for $q=0$ the scalar is constant. Since the boundary lies at $r\to\infty$, $\varphi' <0$ means that the scalar increases toward the interior. This solution is the planar three-equal-charge STU branch and admits an eleven-dimensional uplift \cite{Cvetic:1999xp,Lu:2013ura}.

Euclidean regularity gives
\begin{equation}
T=\frac{f'(r_h)}{4\pi h(r_h)^{3/2}}=\frac{3g^2}{4\pi}\sqrt{r_h(r_h+q)}.
\label{eq:T}
\end{equation}
The entropy density and chemical potential are
\begin{equation}
s_{\rm BH}=\frac{r_h^2h(r_h)^{3/2}}{4G_4},\qquad
\mu=\frac{\sqrt{3qm}}{r_h+q}=\sqrt3g\sqrt{q(r_h+q)}.
\label{eq:smu}
\end{equation}
In these coordinates $[r]=[q]=[m]=[t]={\rm length}$, $[g]={\rm length}^{-1}$, and $x,y$ are dimensionless. Choosing the boundary metric $-\dd t^2+g^{-2}(\dd x^2+\dd y^2)$ gives the physical strip width $\ell_{\rm phys}=\ell/g$. In our numerical figures, we set $g=r_h=1$ and display $q/r_h$, $r/r_h$ and $\ell T$; the last label denotes $T\ell_{\rm phys}=T\ell/g$ when units are restored. The quantity $\mu$ in \cref{eq:smu} is the boundary gauge-potential difference; a chemical potential in energy units includes the charge normalization in the covariant derivative.

The eleven-dimensional uplift relates this radial scalar flow to a varying internal geometry. The nonlinear $U(1)^4$ reduction and uplift ansatz are given in Ref.~\cite{Cvetic:1999xp}. The $U(1)^4$ truncation is described by the scalar functions
\begin{equation}
X_i=H_i^{-1}(H_1H_2H_3H_4)^{1/4},\qquad \prod_{i=1}^4X_i=1.
\label{eq:Xi}
\end{equation}
For
\begin{equation}
H_1=H_2=H_3=h,\qquad H_4=1,
\label{eq:Hequal}
\end{equation}
we have
\begin{equation}
X_{1,2,3}=h^{-1/4},\qquad X_4=h^{3/4}.
\label{eq:Xequal}
\end{equation}
The eleven-dimensional metric takes the standard form
\begin{multline}
\dd s_{11}^2=\widetilde\Delta^{2/3}\dd s_4^2
+g_{\rm STU}^{-2}\widetilde\Delta^{-1/3}\sum_{i=1}^{4}X_i^{-1}\Big[
\dd\mu_i^2\\
+\mu_i^2(\dd\phi_i+g_{\rm STU}A^i)^2\Big].
\label{eq:uplift}
\end{multline}
Here $\sum_i\mu_i^2=1$ and $\widetilde\Delta=\sum_iX_i\mu_i^2$. In the conventions of \cref{eq:emdaction}, $g=2g_{\rm STU}$.

At the equatorial locus $\mu_4=0$, $\widetilde\Delta=h^{-1/4}$. The three equal-charge angular blocks have coefficient
\begin{equation}
g_{\rm STU}^{-2}\widetilde\Delta^{-1/3}X_1^{-1}
=g_{\rm STU}^{-2}h^{1/3}.
\label{eq:blockcoeff}
\end{equation}
The constraint on $\mu_{1,2,3}$ leaves two latitude directions, and the three $\phi_i$ give three azimuthal directions. These five directions share the expanding metric coefficient in \cref{eq:blockcoeff}. By contrast, the $i=4$ block scales locally as $\widetilde\Delta^{-1/3}X_4^{-1}\propto h^{-2/3}$. These scalings characterize the local metric coefficients. The expanding five-dimensional locus has proper radius
\begin{equation}
R_5(r)=R_{5,0}h(r)^{1/6}
=R_{5,0}\exp\left[\frac{\varphi(r)}{3\sqrt3}\right].
\label{eq:R5}
\end{equation}
With $R_{5,0}^{-1}=\kappa g$, the inverse proper radius must be converted to four-dimensional Einstein-frame energy. At $\mu_4=0$ the external Weyl factor gives $E_4=\widetilde\Delta^{1/3}E_{11}=h^{-1/12}E_{11}$. The resulting local mass estimate is
\begin{equation}
m_{\rm KK}(r)=\kappa g\,h(r)^{-1/4}
=\kappa g\exp\left[-\frac{\varphi(r)}{2\sqrt3}\right].
\label{eq:mKKemd}
\end{equation}
The internal radius therefore grows inward together with the scalar, while this local mass estimate decreases.
An adiabatic KK description requires slow variation over a KK wavelength.
At $q=0$, the round internal radius is $2L$, so the KK and AdS curvature
scales are comparable \cite{Cvetic:1999xp}.
\subsection{Species scale and local geometric resolution}
\label{sec:framework}

We specify a conditional tower-counting model motivated by this local geometry and compare its species scale with scales of the four-dimensional background.

Seven-dimensional Weyl counting sets the reference cutoff. We retain
the five-dimensional continuum model to check sensitivity to the
spectral assumption---in either model an adiabatic interpretation of
the local KK gap requires slow variation over a KK wavelength.
From \cref{eq:mKKemd},
\begin{equation}
\epsilon_{\rm ad}
=\frac{|\nabla m_{\rm KK}|}{m_{\rm KK}^{\,2}}
=\frac{|\nabla\varphi|}{2\sqrt3\,m_{\rm KK}}\ll1 ,
\label{eq:adiabatic}
\end{equation}
or $|\nabla\varphi|\ll2\sqrt3\,m_{\rm KK}$ in the norm of the
four-dimensional metric. The internal eigenbasis must vary slowly as
well, on scales set by the relevant splittings. A zero-mode EFT
requires $\Lambda_{\rm geom}\ll m_{\rm KK}$.

Recent amplitude and loop-based analyses make explicit that the gravitational cutoff must be inferred self-consistently from the states that remain light below it \cite{CaronHuotLi:2025,BentoMelo:2025,BedroyaMishraWiesner:2025}. Let the gravitational EFT live in $D$ spacetime dimensions with reduced Planck scale $M_D$, defined by $M_D^{D-2}=(8\pi G_D)^{-1}$. Suppose that at a bulk point $x$ a tower has characteristic gap $m_{\rm tower}(x)$ and cumulative counting function
\begin{equation}
N(\Lambda,x)=C_p\left(\frac{\Lambda}{m_{\rm tower}(x)}\right)^p,
\label{eq:towercount}
\end{equation}
where $p$ is the effective momentum-space dimension of the tower and $C_p$ includes degeneracies and order-one geometric factors. The $D$-dimensional species relation \cite{DvaliRedi:2007,VanDeHeisteeg:2024,BentoMelo:2025} is
\begin{equation}
\Lambda_{\rm sp}^{D-2}(x)=\frac{M_D^{D-2}}{N(\Lambda_{\rm sp},x)}.
\label{eq:speciesD}
\end{equation}
Substitution of \cref{eq:towercount} gives
\begin{equation}
\Lambda_{\rm sp}(x)=\left[\frac{M_D^{D-2}m_{\rm tower}(x)^p}{C_p}\right]^{\frac{1}{D-2+p}}.
\label{eq:speciesgeneral}
\end{equation}
The species scale falls more slowly than the elementary tower gap because the number of states is evaluated self-consistently at the cutoff. For comparison we use a five-dimensional continuum count with the mass estimate in \cref{eq:mKKemd},
\begin{equation}
N_{\rm sp}(\Lambda,r)
=C_5\left(\frac{\Lambda}{m_{\rm KK}(r)}\right)^5,
\label{eq:N5}
\end{equation}
so the assumed tower exponent is $p=5$. With the four-dimensional gravitational scale, $D=4$, the species relation becomes
\begin{equation}
\Lambda_{\rm sp}^7=\frac{M_4^2m_{\rm KK}^5}{C_5}.
\label{eq:species4p5}
\end{equation}
Using the mass estimate in \cref{eq:mKKemd}, this gives
\begin{equation}
\Lambda_{\rm sp}(r)
=\left[\frac{M_4^2m_{\rm KK}(r)^5}{C_5}\right]^{1/7}.
\label{eq:Lspemd}
\end{equation}
Defining $\nu=M_4/g$ and taking $\kappa=1/2$ in the round-radius normalization,
\begin{equation}
\begin{aligned}
\frac{\Lambda_{\rm sp}(r)}{g}
&=\left(\frac{\nu^2\kappa^5}{C_5}\right)^{1/7}h(r)^{-5/28}\\
&=\left(\frac{\nu^2\kappa^5}{C_5}\right)^{1/7}
\exp\left[-\frac{5\varphi(r)}{14\sqrt3}\right].
\end{aligned}
\label{eq:Lspdimless}
\end{equation}
\Cref{fig:upliftscales} shows the different radial exponents.

\begin{center}
\begin{minipage}{\columnwidth}
\centering
\includegraphics[width=\columnwidth]{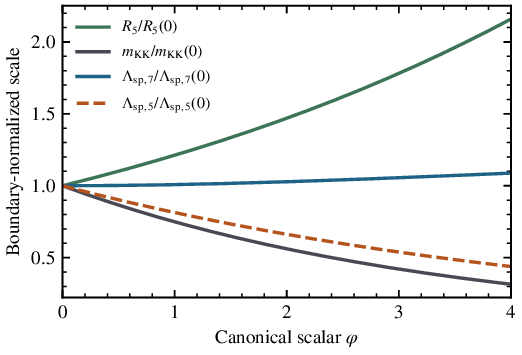}
\captionof{figure}{Internal radius, Einstein-frame local mass estimate, and self-consistent species scale as functions of the canonical scalar. All curves are normalized at zero charge. The mass slope includes the external Weyl conversion---the two species curves have radial dependence $\Lambda_{{\rm sp},5}\propto h^{-5/28}$ for the five-dimensional count and $\Lambda_{{\rm sp},7}\propto\mathcal V_7(h)^{-1/9}$ for the seven-dimensional Weyl count.}
\label{fig:upliftscales}
\end{minipage}
\end{center}

A compact seven-dimensional space has a seven-dimensional asymptotic Weyl count. At $q=0$ the internal space is round, and the full $S^7$ spectrum has seven-dimensional asymptotic counting. Five-dimensional intermediate counting would require a spectral window that resolves the expanding sector while leaving the transverse modes heavy.

The gap estimates are equatorial. In four-dimensional Einstein-frame units
the estimates are $m_\perp=\kappa g h^{1/4}$ and $m_\parallel=m_{\rm KK}$---the
window $m_\parallel\ll\Lambda\ll m_\perp$ requires a parametric separation
between the transverse directions and the expanding sector at the chosen
radial position.

At the five-dimensional horizon onset for $\nu=30$, $h(r_h)\simeq1.95$. The two equatorial proper inverse-length estimates differ by only $h(r_h)^{1/2}\simeq1.40$, and the modeled ratio is $\Lambda_{\rm sp}(r_h)/m_{\rm KK}(r_h)\simeq3.38$. These estimates give no parametric support for a five-dimensional spectral window at that crossing. The cutoff exceeds both gap estimates. Additional harmonics and flux-coupled fields can affect the radial dependence and effective exponent as well as $\kappa$ and $C_5$. Flux quantization also constrains the physical parameters of a top-down compactification. The numerical results below test the stated tower counts on an upliftable EMD background, with their eleven-dimensional interpretation depending on the full spectrum and matching data \cite{CalderonCastellanoHerraez:2025,Michinobu:2026}.

\paragraph{Seven-dimensional Weyl baseline.}
The external warp factor sets the mass units. The principal internal
mass-squared symbol---with $A_{\rm ext}=\widetilde\Delta^{2/3}$ from
\cref{eq:uplift} and internal metric $g_{\rm int}$ at fixed $r$---is
$A_{\rm ext} g_{\rm int}^{ab}\xi_a\xi_b$ in four-dimensional
Einstein-frame units, where $\xi_a$ is the internal covector.
The Weyl measure after momentum integration is
$A_{\rm ext}^{-7/2}\dd V_{\rm int}$ \cite{Hormander:1968}.

The determinant follows from the normal cofactor. Embed the unit
$S^7$ in $\mathbb R^8$ with unit normal
$Y=(\mu_i\cos\phi_i,\mu_i\sin\phi_i)_{i=1}^{4}$---the unwarped
internal metric at each point is the restriction of the ambient
quadratic form $D_X=\operatorname{diag}(X_i^{-1},X_i^{-1})_{i=1}^4$
to $Y^\perp$.
In a round orthonormal frame the cofactor is
$\det D_X\,Y^{\mathsf T}D_X^{-1}Y=\widetilde\Delta$.
Including the warp factors gives the metric volume
$\dd V_{\rm int}=(2L)^7\widetilde\Delta^{-2/3}\dd\Omega_7$ and
the phase-space measure $(2L)^7\widetilde\Delta^{-3}\dd\Omega_7$.

The angular average reduces to one integral. On the three-equal-charge
branch the round-sphere measure assigns $v=\mu_4^2$ the density
$3(1-v)^2$ on $[0,1]$---integrating with this weight gives the
optical volume in units of its neutral value
\begin{equation}
\mathcal V_7(h)=3h^{3/4}\int_0^1
\frac{(1-v)^2\,\dd v}{[1+(h-1)v]^3},\qquad
\mathcal V_7(1)=1.
\label{eq:opticalVolume}
\end{equation}
The factor per physical polarization is $2/7!$. It comes from the
product of the unit momentum-ball phase-space factor and the
unit-sphere volume, so it fixes the normalization of the Weyl count
and of the cutoff determined by the species relation.
\begin{align}
N_7(\Lambda,r)&=C_7\,\mathcal V_7(h)(2L\Lambda)^7,\qquad
C_7=\frac{2\mathcal D}{7!},
\label{eq:N7}\\
\frac{\Lambda_{{\rm sp},7}(r)}{g}
&=\left[\frac{\nu^2}{2^7 C_7\,\mathcal V_7(h)}\right]^{1/9}.
\label{eq:Lsp7}
\end{align}
We assign unit weight to each high-frequency physical polarization, with
$\mathcal D=44+84+128=256$ for the eleven-dimensional metric,
three-form, and gravitino \cite{CremmerJuliaScherk:1978,DuffNilssonPope:1986}.
The count is asymptotic at fixed $r$. If the cutoff lies near the
first KK levels, a species estimate requires discrete eigenvalues,
flux-induced mixing, and spin-dependent gravitational matching.

\paragraph{Discrete neutral count from ABJM.}
At neutrality the internal fiber is round. The $S^7$ compactification
has ABJM as its UV dual at Chern--Simons level $k=1$ \cite{ABJM:2008}---the
spin-2 fields sit in the degree-$n$ spherical-harmonic
representations with masses, dual dimensions, and multiplicities given by
\begin{align}
m_n^2L^2&=\frac{n(n+6)}4=\Delta_n(\Delta_n-3),\qquad
\Delta_n=3+\frac n2,
\label{eq:abjmSpinTwo}\\
d_n&=\binom{n+7}{7}-\binom{n+5}{7}.
\label{eq:spinTwoDegeneracies}
\end{align}
At a given level the operator dimensions come with a multiplicity
$d_n$ that counts independent spin-2 fields, equivalently the
components of the dual single-particle spin-2 operators, with the
convention $\binom{j}{7}=0$ for $j<7$
\cite{NilssonPadellaroPope:2019}. The cutoff selects entire harmonic
levels. As for BTZ in \cref{eq:CFTspeciesCount}, we set
$\lambda=L\Lambda$, retain levels with
$\Delta_n(\Delta_n-3)\leq\lambda^2$, and give the physical
polarizations unit weight as in \cref{eq:N7}.
\begin{equation}
N_2(\lambda)=2+5\sum_{\substack{n\geq1\\m_nL\leq\lambda}}d_n .
\label{eq:ABJMoperatorCount}
\end{equation}
The constant $2$ counts the massless graviton. Each massive
four-dimensional spin-2 field contributes five polarizations, and the
cutoff is the supremum of $\lambda$ for which
$\lambda^2 N_2(\lambda)\leq\nu^2$, with one-sided counts quoted when
the supremum is a spectral jump. A complete neutral count requires the
other supergravity towers.

The rank normalization follows from flux quantization. In the
M-theory regime the leading flux relation is
$(2L)^6=32\pi^2 kN_{\rm ABJM}\ell_{11}^6$---reducing the
eleven-dimensional Newton constant through
$G_4=G_{11}/\operatorname{Vol}(S^7/\mathbb Z_k)$ fixes the bulk
Planck-to-AdS hierarchy in terms of the gauge-group rank,
\begin{equation}
\nu^2=M_4^2 L^2
=\frac{\sqrt{2k}}{12\pi}\,N_{\rm ABJM}^{3/2}.
\label{eq:abjmRank}
\end{equation}
The leading ABJM ranks for the three bulk benchmarks appear in
\cref{tab:neutralSpecies}
\cite{ABJM:2008,BinderChesterPufu:2020}.

\begin{table}[t]
\centering
\caption{All neutral benchmarks use $k=1$. The inferred ranks follow
at leading order from \cref{eq:abjmRank}---$N_2$ counts spin-2
polarizations, with the arrow marking the counts on either side of a
spectral jump at the cutoff. The last column gives the
all-polarization seven-dimensional Weyl estimate.}
\label{tab:neutralSpecies}
\begin{tabular}{@{}rrrrr@{}}
\toprule
$\nu$ & $N_{\rm ABJM}$ & $N_2$ & $L\Lambda_{\rm sp,2}$ &
$L\Lambda_{{\rm sp},7}$\\
\midrule
10  & 192  & $42$ & 1.543 & 1.254\\
30  & 832  & $217$ & 2.037 & 1.601\\
100 & 4142 & $777\to2247$ & 3.162 & 2.092\\
\bottomrule
\end{tabular}
\end{table}

The cutoff moves when the count is restricted. At the neutral Weyl
cutoff for $\nu=30$, the massless graviton and eight degree-one
fields give $42$ polarizations---the degree-two fields enter
once the species equation is solved using the spin-2 tower alone.
The resulting cutoff is $L\Lambda_{\rm sp,2}\simeq2.037$.

A local species scale becomes a calculability criterion only after it is compared with the physical scales entering the gravitational derivative expansion. In a Wilsonian description, integrating out massive states generates local higher-derivative operators,
\begin{equation}
\mathcal L_{\rm EFT}
=
\mathcal L_{2}
+
\sum_a c_a\,
\frac{\mathcal O_a}{\Lambda_{\rm sp}^{\,\Delta_a-4}}
+\cdots,
\label{eq:WilsonianExpansion}
\end{equation}
where the coefficients $c_a$ encode microscopic threshold and matching information. Gravity as an EFT is organized in this way \cite{Donoghue:1994dn}; explicit analyses of towers further show that integrating out a dense spectrum generates higher-derivative corrections whose parametric importance is tied to the species scale, while their coefficient-level normalization retains information about the microscopic spectrum and matching prescription \cite{CalderonInfante:2024,CastellanoHerraezIbanez:2024,BentoMelo:2025,CaronHuotLi:2025}.

To test a given background, we first isolate the invariant local scales that measure the curvature and matter gradients sampled by the EFT. For the four-dimensional EMD model we use
\begin{align}
\Lambda_R&=\left(\frac{R_{\mu\nu\rho\sigma}R^{\mu\nu\rho\sigma}}{24}\right)^{1/4},
&\Lambda_\varphi&=\sqrt{\nabla_\mu\varphi\nabla^\mu\varphi},\nonumber\\
\Lambda_A&=\sqrt{\nabla_\mu A_{\rm warp}\nabla^\mu A_{\rm warp}},\nonumber\\
\Lambda_F&=\left(\frac{e^{\varphi/\sqrt3}|F_{\mu\nu}F^{\mu\nu}|}{2}\right)^{1/2}.
\label{eq:geomentries}
\end{align}
With the gauge normalization in \cref{eq:emdaction}, $F^2$ has dimension $\mathrm{length}^{-2}$, so the square root in $\Lambda_F$ is required for an inverse-length scale. The normalization of $\Lambda_R$ is chosen so that pure $\AdS_4$ has $\Lambda_R=g$. We then define the equal-weight resolution benchmark
\begin{equation}
\Lambda_{\rm geom}(x)
=
\max\{\Lambda_R,\Lambda_\varphi,\Lambda_A,\Lambda_F,\ldots\}.
\label{eq:Lgeomgeneral}
\end{equation}
This definition is a reference diagnostic for the local resolution demanded by the background. A complete Wilsonian matching calculation would weight the corresponding higher-derivative structures according to their operator-dependent threshold coefficients. The definition in \cref{eq:Lgeomgeneral} therefore provides a reproducible reference normalization against which the species hierarchy can be mapped over complete extremal surfaces. Here $A_{\rm warp}=\frac12\log P$ is the norm of the planar spatial warp factor with its boundary normalization fixed. A large value of the ratio below supplies a necessary hierarchy test; higher derivatives, state-dependent momenta, and the entropy functional's extrinsic-curvature terms must also be controlled.

The corresponding control ratio is
\begin{equation}
\mathcal C(x)
=
\frac{\Lambda_{\rm sp}(x)}{\Lambda_{\rm geom}(x)}.
\label{eq:Cemd}
\end{equation}
The radial dependence of the denominator is fixed by the EMD background; that of the numerator follows from the stated tower hypothesis. Determining the coefficient-level location at which a particular higher-derivative correction becomes order one requires more detailed matching information; this location can shift relative to the reference condition $\mathcal C=1$.

The geometry is common to both counts. We use a subscript $p$ on the
number of states, cutoff, or ratio when the count must be specified---the
dependence of $\mathcal C_p$ on the model enters through the numerator.

We now evaluate the local scales for the four-dimensional solution. For the metric in \cref{eq:emdmetric}, the non-curvature entries in \cref{eq:geomentries} are
\begin{align}
\Lambda_\varphi(r)&=\sqrt{f}\,h^{-3/4}
\frac{\sqrt3q}{2r(r+q)},
\label{eq:Lphi}\\
\Lambda_A(r)&=\sqrt{f}\,h^{-3/4}
\left|\frac1r-\frac{3q}{4r(r+q)}\right|,
\label{eq:LA}\\
\Lambda_F(r)&=\left[
\frac{h^{1/2}(3qm)}{(r+q)^4}
\right]^{1/2}.
\label{eq:LF}
\end{align}
The curvature invariant is evaluated from the orthonormal sectional curvatures in \cref{app:curvature}. Increasing the charge expands the internal sector, lowers the modeled KK mass scale, and enhances the electric scale and exterior matter gradients. For the five-dimensional count the combined effect drives $\mathcal C(r)$ downward near the horizon, while toward the ultraviolet the ratio approaches its asymptotic AdS value and control improves. Within this model, this is the first point at which an observable-independent radial species boundary can appear in the calculation.

The Weyl cutoff varies weakly with radius. In the range shown,
its radial dependence comes through the optical volume---the increase
of the electric resolution scale with charge can drive the near-horizon
ratio to unity for this count as well.

To track coefficient-level sensitivity, we introduce a deformation of the reference benchmark
\begin{equation}
\Lambda_{\rm geom}^{(\boldsymbol\xi)}(x)
=
\max\left\{
\xi_R\Lambda_R,
\xi_\varphi\Lambda_\varphi,
\xi_A\Lambda_A,
\xi_F\Lambda_F,\ldots
\right\},
\label{eq:LgeomWeighted}
\end{equation}
with
\begin{equation}
\mathcal C^{(\boldsymbol\xi)}(x)
=
\frac{\Lambda_{\rm sp}(x)}
{\Lambda_{\rm geom}^{(\boldsymbol\xi)}(x)}.
\label{eq:Cweighted}
\end{equation}
The parameters $\xi_i$ are sensitivity weights that represent possible relative Wilsonian reweightings of the local structures. If
\begin{equation}
\xi_-\leq\xi_i\leq\xi_+
\qquad\text{for all }i,
\end{equation}
then the reference benchmark obeys
\begin{equation}
\xi_-\Lambda_{\rm geom}
\leq
\Lambda_{\rm geom}^{(\boldsymbol\xi)}
\leq
\xi_+\Lambda_{\rm geom},
\label{eq:LgeomBounds}
\end{equation}
and therefore
\begin{equation}
\frac{\mathcal C}{\xi_+}
\leq
\mathcal C^{(\boldsymbol\xi)}
\leq
\frac{\mathcal C}{\xi_-}.
\label{eq:CmatchingBounds}
\end{equation}
These inequalities make explicit that the complete-surface construction is fixed once the background and tower model are specified, whereas the precise coefficient-level position of the crossing can move under microscopic matching. The numerical figures below use the equal-weight benchmark in \cref{eq:Lgeomgeneral}; the sensitivity parameters in \cref{eq:LgeomWeighted} are retained only to track this matching dependence.

\begin{center}
\begin{minipage}{\columnwidth}
\centering
\includegraphics[width=\columnwidth]{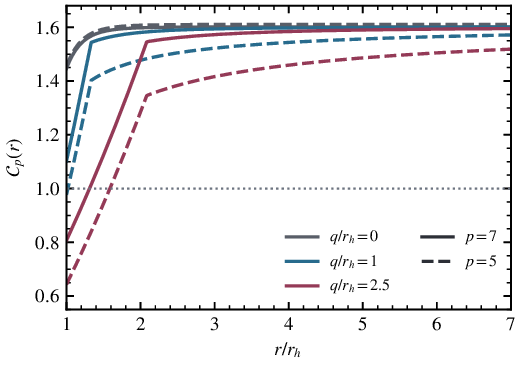}
\captionof{figure}{Local species-to-resolution ratio for $M_4/g=30$, $\kappa=1/2$, and $C_5=1$, using the equal-weight benchmark in \cref{eq:Lgeomgeneral}. The horizontal line marks the reference species-control boundary $\mathcal C=1$. The species-to-resolution ratio is plotted for each count and each displayed charge---the solid curves use $p=7$ and the dashed curves use the conditional $p=5$ tower model. The radial dependence follows from the assumed mass scaling and EMD background, while a microscopic Wilsonian matching can shift the coefficient-level position of the crossing.}
\label{fig:localcontrol}
\end{minipage}
\end{center}

\section{Species bounds on holographic entanglement}
\label{sec:emdentanglement}

\subsection{Complete-surface control and strip entanglement}
\label{sec:strip}
\label{sec:ellEFT}

The local profile becomes an observable-level statement only after specifying the bulk saddle. For an extremal surface $\gamma_A$, we define
\begin{equation}
\mathcal C_{\gamma_A}=\inf_{x\in\gamma_A}\mathcal C(x).
\label{eq:Csurface}
\end{equation}
A parametrically controlled calculation requires $\mathcal C_{\gamma_A}\gg1$, with the benchmark boundary defined by $\mathcal C_{\gamma_A}=1$. Restricting the test to the turning point is justified only after monotonicity has been established; definition \eqref{eq:Csurface} does not require that assumption.

For a static, translationally invariant strip parameterized by a turning radius $r_*$, the surface spans all $r\ge r_*$. Hence
\begin{equation}
\mathcal C_\gamma(r_*)=\inf_{r\ge r_*}\mathcal C(r).
\label{eq:Cstrip}
\end{equation}
For the EMD benchmark $\nu=30$, all boundary-anchored surfaces reach the asymptotic region, where $\mathcal C_{\rm UV}=(\nu^2\kappa^5/C_5)^{1/7}\simeq1.61069$ in the five-dimensional model. Thus $\mathcal C_\gamma\leq\mathcal C_{\rm UV}$, and the finite-width results below locate the unit-ratio boundary within this model.

The Weyl value is close to this bound. At $\nu=30$ the neutral
asymptotic region gives the seven-dimensional limit $1.6013$---this
value bounds the infimum for every strip in the Weyl model because
each surface reaches that region.

At fixed time, choose the boundary strip
\begin{equation}
\begin{aligned}
A=\Bigl\{(x,y):{}&
-\frac\ell2\le x\le\frac\ell2,\\
&
-\frac{L_y}{2}\le y\le\frac{L_y}{2}
\Bigr\},
\qquad L_y\to\infty .
\end{aligned}
\label{eq:stripregion}
\end{equation}
Parameterize the symmetric bulk surface by $x=x(r)$. Its induced metric is
\begin{equation}
\dd s_\gamma^2
=h^{3/2}\left[
\left(\frac1f+r^2x'^2\right)\dd r^2
+r^2\dd y^2
\right].
\label{eq:induced}
\end{equation}
Defining
\begin{equation}
P(r)=r^2h(r)^{3/2},
\label{eq:Pdef}
\end{equation}
the area density is
\begin{equation}
\frac{\mathcal A}{L_y}
=2\int_{r_*}^{r_{\max}}\dd r\,
P(r)\sqrt{x'(r)^2+\frac{1}{r^2f(r)}}.
\label{eq:areafunctional}
\end{equation}
Translation invariance along $x$ yields the conserved momentum
\begin{equation}
\frac{P x'}{\sqrt{x'^2+1/(r^2f)}}=P_*,
\qquad P_*=P(r_*),
\label{eq:firstintegral}
\end{equation}
where $x'\to\infty$ at the turning point. Solving,
\begin{equation}
x'(r)
=\frac{P_*}{r\sqrt{f(r)}\sqrt{P(r)^2-P_*^2}}.
\label{eq:xprime}
\end{equation}

The surface also carries extrinsic curvature, which enters higher-derivative entropy functionals even when its mean curvature vanishes \cite{Dong:2013qoa}. Writing the spatial metric as $\dd r^2/B+e^{2W}(\dd x^2+\dd y^2)$, with $B=fh^{-3/2}$ and $W=\frac12\log P$, the static RT strip obeys
\begin{equation}
K_{ij}^{(n)}K_{(n)}^{ij}
=2B(W')^2\left(\frac{P_*}{P}\right)^2.
\label{eq:stripExtrinsic}
\end{equation}
The timelike second fundamental form vanishes. Since $P'>0$, the normalized scale $\sqrt{K_{ij}^{(n)}K_{(n)}^{ij}/2}\leq\Lambda_A$ is bounded by an entry already retained in \cref{eq:Lgeomgeneral}; the unnormalized norm differs by $\sqrt2$. This bounds the leading strip extrinsic scale within the geometric benchmark.
The relation between the turning point and the boundary width is therefore
\begin{equation}
\frac\ell2
=\int_{r_*}^{\infty}\dd r\,
\frac{P_*}{r\sqrt f\sqrt{P^2-P_*^2}}.
\label{eq:width}
\end{equation}
The on-shell area is
\begin{equation}
\frac{\mathcal A}{L_y}
=2\int_{r_*}^{r_{\max}}\dd r\,
\frac{P(r)}
{r\sqrt{f(r)}\sqrt{1-[P_*/P(r)]^2}}.
\label{eq:areaonshell}
\end{equation}

The numerical treatment of the integrable tip singularity and the UV subtraction are described in \cref{app:stripnumerics}; they do not affect the turning-point map used below.

The radial profile in \cref{fig:localcontrol} can be converted into a boundary calculability scale. When $\mathcal C(r)$ is below one near the horizon and crosses upward at an exterior radius, define $r_{\rm EFT}$ as the outermost solution of
\begin{equation}
\mathcal C(r_{\rm EFT})=1.
\label{eq:rEFT}
\end{equation}
Provided the asymptotic region passes the benchmark and no further exterior crossing is present, every strip with $r_*\ge r_{\rm EFT}$ satisfies the unit-ratio test over the complete surface, whereas a strip with $r_*<r_{\rm EFT}$ intersects the region beyond the benchmark. Using the UV/IR relation \eqref{eq:width}, this gives
\begin{equation}
(\ell_{\rm phys}T)_{\rm EFT}=\frac{T}{g}\ell(r_{\rm EFT}).
\label{eq:ellEFT}
\end{equation}
If the complete exterior satisfies $\inf_{r>r_h}\mathcal C(r)\ge1$, no exterior region fails this benchmark. The horizon value alone is sufficient only when it is the exterior minimum.

For $\kappa=1/2$ and $C_5=1$, the onset charges are given in \cref{tab:chargedSpecies}.

The sampled minima occur at the horizon. For each of the three
hierarchy choices in \cref{tab:chargedSpecies}, the continuum count
is evaluated at the onset charge---we check the slow-variation
condition over the full exterior at that charge. For $\nu=30$,
$\epsilon_{\rm ad}$ peaks at $0.22$ for the $p=5$ onset and
$0.29$ for the $p=7$ onset. Its largest reported value is $0.54$
at the $p=7$ onset for $\nu=100$, so the charged thresholds
remain local spectral benchmarks.

\begin{table}[t]
\centering
\caption{The onset depends on the count. For each hierarchy choice
and each model the charge $Q_{h,p}=(q/r_h)_{\mathcal C_p(r_h)=1}$
marks unity at the horizon---the effective count
$N_{h,p}=N_p(\Lambda_{{\rm sp},p},r_h)$ is evaluated at the
corresponding local species cutoff there.}
\label{tab:chargedSpecies}
\begin{tabular}{@{}rrrrr@{}}
\toprule
$\nu$ & $Q_{h,5}$ & $Q_{h,7}$ & $N_{h,5}$ & $N_{h,7}$\\
\midrule
10  & 0.48859 & 0.68261 & 83.2 & 63.3\\
30  & 0.95145 & 1.30975 & 440.5 & 348.1\\
100 & 2.01442 & 2.97178 & 2873.0 & 2235.4\\
\bottomrule
\end{tabular}
\end{table}

Increasing the Planck/AdS hierarchy raises the species scale and delays the crossing. Beyond the onset, the maximum width passing the benchmark decreases as the charge increases. For $M_4/g=30$ in the five-dimensional model,
\begin{equation}
\begin{aligned}
(q/r_h,(\ell T)_{\rm EFT})
\simeq{}&(2.77,0.201),\\
&(4.62,0.149),\quad(11.54,0.091).
\end{aligned}
\label{eq:benchpoints}
\end{equation}

The Weyl test admits wider strips. For the seven-dimensional count
the corresponding values of $(\ell T)_{\rm EFT}$ are $0.251$, $0.181$,
and $0.109$---the radial boundary lies closer to the horizon at
these charges, so the allowed surfaces can turn deeper.

The lower panel of \cref{fig:emdwidth} shows the boundary where it lies within the plotted range. As $r_{\rm EFT}\to r_h^+$, the width diverges logarithmically because the blackening zero approaches the strip turning point.

\begin{center}
\begin{minipage}{\columnwidth}
\centering
\includegraphics[width=\columnwidth]{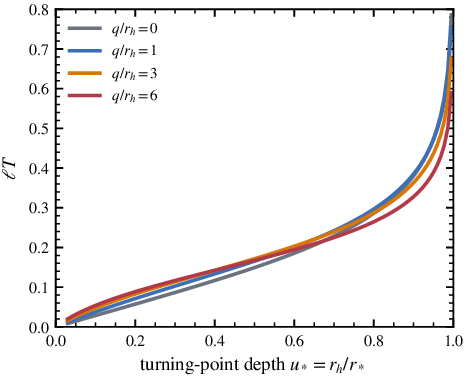}\par\medskip
\includegraphics[width=\columnwidth]{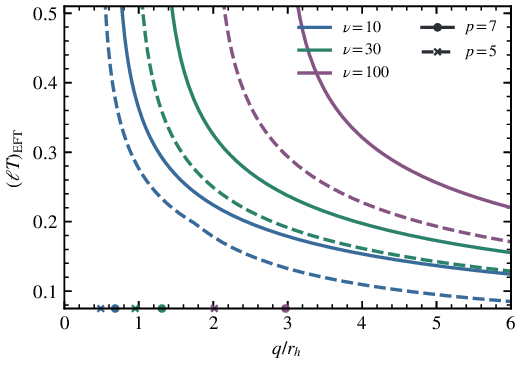}
\captionof{figure}{From radial depth to a boundary calculability scale. Upper panel: the numerical UV/IR map gives a growing strip width as $r_*$ approaches the horizon. Charge changes the conversion between radial depth and $\ell T$. The lower panel gives the limiting width for the $p=7$ solid curves and the $p=5$ dashed curves---circles and crosses mark the respective charges where the limit first appears. The corresponding width diverges as the onset is approached from above and extends beyond the top of the panel. Every exterior strip passes the unit-ratio test up to the onset. Above it, widths up to the corresponding curve pass the benchmark.}
\label{fig:emdwidth}
\end{minipage}
\end{center}

These numerical crossings define benchmark boundaries for the assumed tower counts. Their locations depend on the spectral hypothesis as well as $\kappa$, $C_5$, $M_4/g$, and the Wilsonian weighting implicit in $\Lambda_{\rm geom}$. The structural result is the map from a local tower-induced cutoff to a boundary width; recent EFT calculations make explicit the corresponding scheme dependence of local KK threshold coefficients \cite{Michinobu:2026}.

\subsection{Mutual information}
\label{sec:MI}

Consider two equal parallel strips, each of width $\ell$, separated by a distance $s$. The leading holographic entropy of their union is the minimum of the disconnected and connected candidates,
\begin{equation}
\mathcal A_{\rm dis}=2\mathcal A(\ell),
\qquad
\mathcal A_{\rm con}
=\mathcal A(s)+\mathcal A(2\ell+s).
\label{eq:MIcandidates}
\end{equation}
Thus
\begin{equation}
\begin{aligned}
I(A:B)
&=\frac{L_y}{4G_4}
\max\{0,2a(\ell)-a(s)-a(2\ell+s)\},\\
a(w)&=\frac{\mathcal A(w)}{L_y}.
\end{aligned}
\label{eq:MI}
\end{equation}
The ultraviolet divergence cancels in this combination. The classical transition is determined by
\begin{equation}
2a(\ell)=a(s_c)+a(2\ell+s_c),
\label{eq:MIroot}
\end{equation}
which is the standard holographic mutual-information transition \cite{Headrick:2010zt,Fischler:2012uv}.

The connected candidate consists of surfaces of widths $s$ and $2\ell+s$. Since the latter extends farther into the bulk, the conservative control diagnostic is
\begin{equation}
\mathcal C_{\rm MI}
=\mathcal C_\gamma[r_*(2\ell+s_c)].
\label{eq:CMI}
\end{equation}
The condition $\mathcal C_{\rm MI}\ge1$ is the reference hierarchy test for the transition. At $\ell T=0.15$, the zero-charge result is
\begin{equation}
\frac{s_c}{\ell}\simeq0.5552.
\label{eq:sc0}
\end{equation}
Charge reduces the critical ratio within the region passing the unit-ratio test. The largest connected component reaches the species boundaries at the following charges for $M_4/g=30$ and $\ell T=0.15$
\begin{equation}
\left.\frac{q}{r_h}\right|_{\mathcal C_{{\rm MI},p}=1}
\simeq
\begin{cases}
1.73814,&p=7,\\
1.25175,&p=5.
\end{cases}
\label{eq:MIcross}
\end{equation}
\Cref{fig:MI} separates the transition passing the reference test from the continuation beyond it.

\begin{center}
\begin{minipage}{\columnwidth}
\centering
\includegraphics[width=\columnwidth]{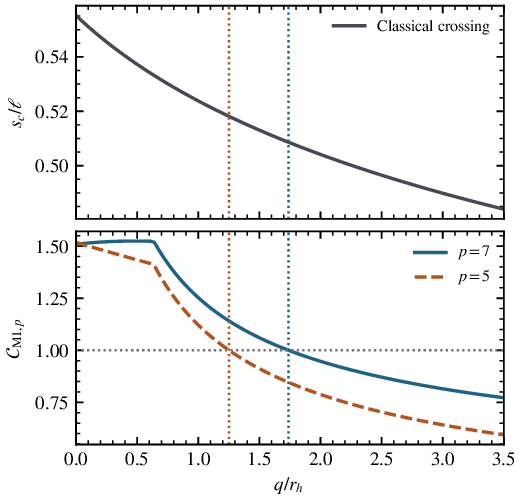}
\captionof{figure}{Critical separation and control ratio of the largest connected component. For $\nu=30$ and $\ell T=0.15$, the lower panel gives the two control ratios on the deepest connected component of the classical saddle---the respective vertical markers locate $\mathcal C_{{\rm MI},7}=1$ and $\mathcal C_{{\rm MI},5}=1$.}
\label{fig:MI}
\end{minipage}
\end{center}

The species bound constrains the applicability of the assumed description rather than the value of the exact mutual information. Beyond the crossing, determining the dominant generalized-entropy candidate requires a microscopic description that remains valid; simply adding KK fields does not restore perturbative control above the species scale.

\section{Lower-dimensional tests and entropy matching}
\label{sec:reductionlowdim}
\label{sec:lowdim}

\subsection{BTZ and the fixed-radius KK null test}
\label{sec:btz}
\label{sec:btzkk}

We begin the lower-dimensional analysis with a geometry whose boundary entanglement entropy is known exactly. Consider planar BTZ \cite{Banados:1992wn},
\begin{align}
\dd s_3^2
&=\frac{L_3^2}{z^2}
\left[
-f(z)\dd t^2
+\frac{\dd z^2}{f(z)}
+\dd x^2
\right],
\nonumber\\
f(z)&=1-\frac{z^2}{z_h^2},
&T&=\frac{1}{2\pi z_h}.
\label{eq:btzmetric}
\end{align}
The Brown--Henneaux central charge \cite{Brown:1986nw} is
\begin{equation}
c=\frac{3L_3}{2G_3}.
\label{eq:BHcentral}
\end{equation}
For a boundary interval of length $\ell$, the geodesic turning point obeys
\begin{equation}
\frac\ell2
=z_h\operatorname{arctanh}
\left(\frac{z_*}{z_h}\right),
\qquad
\frac{z_*}{z_h}
=\tanh(\pi\ell T).
\label{eq:btzturn}
\end{equation}
Its regulated length gives
\begin{equation}
S_{\rm BTZ}(\ell,T)
=\frac c3\log\left[
\frac{\beta}{\pi\epsilon}
\sinh\left(\frac{\pi\ell}{\beta}\right)
\right],
\label{eq:btzentropy}
\end{equation}
where $\beta=T^{-1}$. This expression agrees exactly with the thermal CFT$_2$ replica result \cite{Calabrese:2004eu,Ryu:2006ef}. For $\ell T\gg1$, the geodesic approaches the horizon and generates the extensive thermal term. The upper panel of \cref{fig:btztests} shows both the exact UV/IR map and the finite entropy combination.

Attach a compact circle of physical radius $R_0$ and consider the sector
\begin{equation}
\dd s_4^2
=\dd s_{\rm BTZ}^2+R_0^2\dd\theta^2,
\qquad
\theta\sim\theta+2\pi.
\label{eq:btzS1}
\end{equation}
The direct product in \cref{eq:btzS1} requires matter support; it is not a vacuum AdS$_4$ solution. One classical realization is
\begin{equation}
\begin{aligned}
I_4&=\frac{1}{16\pi G_4}\int\dd^4x\sqrt{-G}
\left[R+\frac{4}{L_3^2}-\frac12(\partial\psi)^2\right],\\
\psi&=\frac{2R_0}{L_3}\theta .
\end{aligned}
\label{eq:BTZsupport}
\end{equation}
For a periodic axion with compatible winding, the equations $R_{MN}=-2G_{MN}/L_3^2+\frac12\partial_M\psi\partial_N\psi$ are satisfied by \cref{eq:btzS1}. This construction isolates a fixed KK radius in a locally homogeneous BTZ geometry. A massless minimally coupled parent scalar has the KK expansion \cite{DuffNilssonPope:1986}
\begin{equation}
\Phi(x,\theta)
=\sum_{n\in\mathbb Z}\Phi_n(x)e^{in\theta},
\qquad
m_n=\frac{|n|}{R_0}.
\label{eq:btzKKtower}
\end{equation}
For one real scalar, the exact count is $N_{\rm scalar}(\Lambda)=1+2\lfloor\Lambda R_0\rfloor$. In the continuum regime $\Lambda R_0\gg1$, a degeneracy factor $d_{\rm KK}$ includes both momentum signs and the specified physical field content, giving
\begin{equation}
N(\Lambda)\simeq d_{\rm KK}\Lambda R_0.
\label{eq:btzcount}
\end{equation}
The three-dimensional species relation \cite{DvaliRedi:2007,VanDeHeisteeg:2024} gives
\begin{equation}
\Lambda_{\rm sp}^{\rm BTZ}
=\sqrt{\frac{M_3}{d_{\rm KK}R_0}}.
\label{eq:btzLsp}
\end{equation}
BTZ is locally $\AdS_3$, so
\begin{equation}
R_{\mu\nu\rho\sigma}R^{\mu\nu\rho\sigma}
=\frac{12}{L_3^4},
\qquad
\Lambda_{\rm geom}
=\left(\frac{K_3}{12}\right)^{1/4}
=\frac1{L_3}.
\label{eq:btzK}
\end{equation}
Therefore
\begin{equation}
\mathcal C_{\rm BTZ}
=\frac{\Lambda_{\rm sp}}{\Lambda_{\rm geom}}
=L_3\sqrt{\frac{M_3}{d_{\rm KK}R_0}},
\label{eq:Cbtz}
\end{equation}
which is independent of $z$, $z_*$ and $\ell$.

Equation~\eqref{eq:Cbtz} is independent of the geodesic turning point. A fixed KK circle in locally homogeneous BTZ therefore produces neither a radial scale $z_{\rm EFT}$ nor an interval scale $\ell_{\rm EFT}$: either all intervals satisfy the benchmark or none do. This null result excludes a threshold arising solely from geodesic depth.

\begin{center}
\begin{minipage}{\columnwidth}
\centering
\includegraphics[width=\columnwidth]{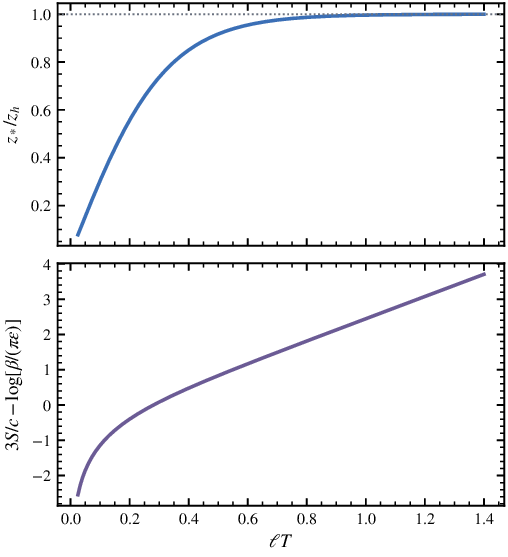}\par\medskip
\includegraphics[width=\columnwidth]{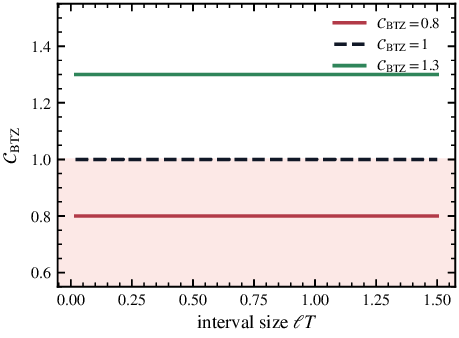}
\captionof{figure}{Exact benchmark and KK null test. Upper panel: BTZ/CFT$_2$, with $z_*/z_h=\tanh(\pi\ell T)$ and $3S/c-\log[\beta/(\pi\epsilon)]=\log\sinh(\pi\ell T)$. Lower panel: BTZ$\times S^1$; the control ratio is independent of interval size because both the KK radius and the local curvature are constant.}
\label{fig:btztests}
\end{minipage}
\end{center}

The absence of an $\ell$-dependent crossing follows directly from the constancy of $\mathcal C_{\rm BTZ}$. Increasing the interval size drives the geodesic closer to the horizon, while the complete geodesic continues to sample the same species-to-geometry ratio. The compactification therefore generates neither a radial species boundary nor a corresponding interval scale $\ell_{\rm EFT}$. This is the null test of the construction: geodesic depth alone is insufficient to generate observable-dependent loss of EFT control. Whether the same background is described by zero modes or by a resolved KK tower is a separate field-content question, organized by $\mathcal R_{\rm KK}$ in Sec.~\ref{sec:KKcorrection}.

\subsection{Entropy matching under dimensional reduction}
\label{sec:reduction}

The circle is held fixed here. Entropy agreement in broad classes of top-down
compactifications was established by Jones and Taylor \cite{Jones:2016doy}.
The wrapped area functional---restricted here to symmetric trial
profiles---agrees with its lower-dimensional Einstein-frame reduction for
each profile, since the induced determinant already gives the equality
before either functional is extremized.

We retain one volume modulus in the reduction from $d+n$ to $d$ dimensions
and use the metric ansatz below, in which the same modulus rescales the
external and internal metric blocks \cite{DuffNilssonPope:1986,Gouteraux:2011qh},
\begin{equation}
\begin{aligned}
\dd s_{d+n}^2
&=
e^{2\alpha\chi(x)}\dd s_{d,E}^2
\\
&\quad+
e^{2\beta\chi(x)}
\widetilde g_{ab}(y)
(\dd y^a+\mathcal A^a)
(\dd y^b+\mathcal A^b),
\end{aligned}
\label{eq:generalKKansatz}
\end{equation}
with $\det\widetilde g$ independent of $x$. The metric $\dd s_{d,E}^2$ is in
Einstein frame when the exponents satisfy
\begin{equation}
(d-2)\alpha+n\beta=0.
\label{eq:EinsteinFrameCondition}
\end{equation}

When $\gamma$ has codimension two in the $d$-dimensional geometry, its lift
$\Gamma=\gamma\times\mathcal K_n$ wraps the entire compact space, and we
restrict the calculation to symmetric profiles on which the KK vectors have
trivial pullback. The induced volume element then factorizes as
\begin{equation}
\sqrt{h_{d+n}}
=
e^{[(d-2)\alpha+n\beta]\chi}
\sqrt{h_d}\sqrt{\widetilde g_n}.
\label{eq:generaldetcancel}
\end{equation}
The condition in \cref{eq:EinsteinFrameCondition} removes the modulus from
the prefactor and leaves
\begin{equation}
\sqrt{h_{d+n}}
=
\sqrt{h_d}\sqrt{\widetilde g_n}.
\end{equation}
The internal integral is the volume
\begin{equation}
V_n
=
\int_{\mathcal K_n}
\dd^ny\,\sqrt{\widetilde g_n},
\end{equation}
which multiplies the area and divides Newton's constant under reduction,
\begin{equation}
\mathcal A_{d+n}[X]
=
V_n\mathcal A_d[X],
\qquad
G_d
=
\frac{G_{d+n}}{V_n},
\label{eq:generalAreaNewton}
\end{equation}
so that
\begin{equation}
\frac{\mathcal A_{d+n}[X]}{4G_{d+n}}
=
\frac{\mathcal A_d[X]}{4G_d}
\label{eq:generalEntropyIdentity}
\end{equation}
for every allowed trial profile $X$.
For static wrapped strips in the STU uplift \eqref{eq:uplift},
the internal volume factor $\widetilde\Delta^{-2/3}$ cancels
the external area factor $\widetilde\Delta^{2/3}$ pointwise.

The identity \cref{eq:generalEntropyIdentity} applies to the full classical
functional, so reducing before extremization preserves the extremal
embedding, its turning point, the boundary-width map, and the competition
between connected and disconnected saddles. Regulated entropies agree when
the regulators are matched. Unit-determinant shape moduli leave the argument
unchanged. For more general warped compactifications, the weighted internal
volume that defines the lower-dimensional Einstein metric replaces $V_n$,
and corresponding entropy relations have been derived in top-down
reductions and by replica methods
\cite{Karch:2014ufa,Jones:2016doy,Das:2022xug,Deddo:2022}. Lower-dimensional
effective descriptions have likewise been used to study renormalized
holographic entanglement under $S^1$ Kaluza--Klein compactification
\cite{Fujita:2023}.

With $d=3$ and $n=1$, we take
\begin{equation}
\alpha=-\frac12,
\qquad
\beta=\frac12
\end{equation}
and obtain the metric
\begin{equation}
\dd s_4^2
=
e^{-\chi}\dd s_{3,E}^2
+
e^{\chi}R_0^2
(\dd\theta+\mathcal A)^2,
\end{equation}
whose lower-dimensional part is in Einstein frame. The functional identity
\cref{eq:generalEntropyIdentity} then equates the four-dimensional entropy
of a region that wraps the entire circle to the three-dimensional entropy
of the corresponding interval, with both functionals evaluated on the same
reduced profile,
\begin{equation}
S_{\rm RT}^{(4)}[A\times S^1]
=
S_{\rm RT}^{(3)}[A].
\label{eq:S4S3sharp}
\end{equation}

The BTZ circle is internal to AdS$_3$. Its volume multiplies the wrapped
area and fixes the leading CFT$_2$ central charge through the reduction of
Newton's constant, which enters the Brown--Henneaux relation as
$G_3=G_4/(2\pi R_0)$ \cite{Brown:1986nw} and gives
\begin{equation}
c=\frac{3\pi R_0 L_3}{G_4},
\qquad M_3 L_3=\frac{c}{12\pi}.
\label{eq:CFTcentralKK}
\end{equation}
The replica twist fields carry weights
$h_n=\bar h_n=\tfrac{c}{24}(n-n^{-1})$. Their two-point function yields the
coefficient $c/3$ in the thermal interval entropy \eqref{eq:btzentropy},
in agreement with the wrapped area calculation \cite{Calabrese:2004eu}.

Each independent mode of the probe scalar contributes a scalar primary in
standard AdS$_3$ quantization, with dimension $\Delta_k$ determined by the
mass relation $m_k^2L_3^2=\Delta_k(\Delta_k-2)$ \cite{Witten:1998qj}.
We denote by $N_{\rm KK}(\lambda)$ the number of those primaries with
$\sqrt{\Delta_k(\Delta_k-2)}\leq\lambda$ and use $\lambda=L_3\Lambda$.
The count includes the mode multiplicities. For a species count restricted
to this tower, the three-dimensional relation \eqref{eq:speciesD} reads
\begin{equation}
\lambda_{\rm sp}N_{\rm KK}(\lambda_{\rm sp})\simeq\frac{c}{12\pi},
\qquad \lambda_{\rm sp}=L_3\Lambda_{\rm sp}.
\label{eq:CFTspeciesCount}
\end{equation}
The discrete staircase gives an approximate crossing.

In the continuum regime the count is smoothed to
$N_{\rm KK}(\lambda)\simeq d_{\rm KK}\lambda R_0/L_3$. The geometric scale is
constant in BTZ. With $\Lambda_{\rm geom}=1/L_3$ throughout the BTZ
geometry, the complete-geodesic ratio satisfies
$\mathcal C_\gamma=\mathcal C_{\rm BTZ}=\lambda_{\rm sp}$ and the benchmark
\cref{eq:Cbtz} can be expressed in terms of the boundary central charge and
the first massive scalar dimension as
\begin{equation}
\mathcal C_{\rm BTZ}^{\,2}
\simeq \frac{c}{12\pi d_{\rm KK}}\sqrt{\Delta_1(\Delta_1-2)}.
\label{eq:CFTcontrolBTZ}
\end{equation}
The first massive scalar KK mode has dimension $\Delta_1$, and a single
real parent scalar gives $d_{\rm KK}=2$. Holding $c$ fixed, a smaller gap
raises the density of KK primaries and lowers the benchmark ratio. The
operator count in the scalar-sourced test of Sec.~\ref{sec:hairy3d} fixes
$L_3\Lambda_{\rm sp}$ through the same fixed-circle tower, and the
complete-geodesic ratio is
$\mathcal C_\gamma=(L_3\Lambda_{\rm sp})/\sup_{z\in\gamma}[L_3\Lambda_{\rm geom}(z)]$.
The interval dependence enters through the geometric scale sampled along
the geodesic.

Equation~\eqref{eq:S4S3sharp} equates two classical functionals. The field
content at semiclassical order is determined separately by the hierarchy
among $m_{\rm KK}$, $\Lambda_{\rm geom}$, and $\Lambda_{\rm sp}$, which sets
whether the massive tower must be retained explicitly in the reduced
entropy calculation.

The massive modes are unresolved when
\begin{equation}
\Lambda_{\rm geom}\ll m_{\rm KK},
\label{eq:reductionZeroMode}
\end{equation}
and can be integrated out. In this hierarchy, the classical functional
identity is accompanied by a Wilsonian semiclassical expansion in the
reduced zero-mode theory, whose local coefficients encode the effects of
the massive KK tower.

Once the geometry resolves the tower below the species scale,
\begin{equation}
m_{\rm KK}
\lesssim
\Lambda_{\rm geom}
\ll
\Lambda_{\rm sp}.
\label{eq:reductionKKcomplete}
\end{equation}
the classical equality \eqref{eq:S4S3sharp} still follows from the
Einstein-frame cancellation in \cref{eq:generaldetcancel}, which is a
property of the wrapped functional independent of whether individual KK
states are kinematically resolved. The reduced theory must retain the tower
explicitly. Matching the states, regulators, gravitational couplings, and
edge sectors gives
\begin{equation}
S_{\rm gen}^{(4)}
=
S_{\rm gen}^{(3,\,{\rm KK\ complete})}.
\label{eq:SgenReductionRegime}
\end{equation}
The reduced generalized entropy has the schematic form
\begin{equation}
\begin{aligned}
S_{\rm gen}^{(3,\,{\rm KK\ complete})}
={}&
\frac{\operatorname{Area}}
{4G_{3,\rm ren}}
+
S_{\rm bulk}^{(0)}
+
\sum_{n\neq0}
S_{\rm bulk}^{(n)}
\\
&+
S_{\rm local}^{\rm match}
+\cdots ,
\end{aligned}
\label{eq:SgenReductionKK}
\end{equation}
with local terms that implement the matching between descriptions. A sum of
sector entropies assumes factorization of the quadratic KK sectors. If the
sectors interact or mix, the semiclassical matching requires their joint
entropy.

When the scales satisfy
\begin{equation}
\Lambda_{\rm geom}
\gtrsim
\Lambda_{\rm sp},
\label{eq:reductionSpecies}
\end{equation}
the finite-order expansion of the lower-dimensional generalized entropy
reaches the benchmark species-control boundary, even though the
two-derivative Einstein-frame reduction still enforces the classical
identity in the wrapped symmetric sector,
\begin{equation}
S_{\rm RT}^{(4)}
=
S_{\rm RT}^{(3)}
\end{equation}
The quantum description follows instead from the ordering of
$m_{\rm KK}$, $\Lambda_{\rm geom}$, and $\Lambda_{\rm sp}$. In the
intermediate hierarchy, the classical functionals coincide profile by
profile. The semiclassical entropy requires the KK-complete theory.

\subsection{\texorpdfstring{Scalar-sourced AdS$_3$ as a positive test}{Scalar-sourced AdS3 as a positive test}}
\label{sec:hairy3d}

The BTZ compactification isolates a null case in which neither $\Lambda_{\rm sp}$ nor $\Lambda_{\rm geom}$ runs. We prescribe the same fixed-circle tower while allowing matter backreaction to generate radial dependence in a three-dimensional geometry. This is a bottom-up test with prescribed fixed tower data.

We use the neutral branch of an analytic Einstein--Maxwell--scalar family \cite{Priyadarshinee:2023hxf},
\begin{multline}
I_3=\frac{1}{16\pi G_3}
\int\dd^3x\sqrt{-g}\Big[
R-\frac12(\partial\phi)^2\\
-\frac14 f(\phi)F^2-V(\phi)\Big],
\label{eq:EMS3action}
\end{multline}
with $F=0$ for the present test. In Poincare-like coordinates,
\begin{equation}
\dd s_3^2
=\frac{L_3^2}{z^2}
\left[
-b(z)\dd t^2
+\frac{e^{2A(z)}}{b(z)}\dd z^2
+\dd x^2
\right],
\label{eq:hairymetric}
\end{equation}
\begin{align}
A(z)&=-\log(1+a^2z^2),
&\phi(z)&=2\operatorname{arsinh}(az),
\label{eq:hairyAphi}\\
b(z)&=1-\frac{\log(1+a^2z^2)}
{\log(1+a^2z_h^2)},
\label{eq:hairyblackening}\\
T&=\frac{a^2z_h}
{2\pi\log(1+a^2z_h^2)}.
\label{eq:hairytemperature}
\end{align}

The scalar potential is part of the specification of this solution. Substitution in the neutral Einstein--scalar equations gives, with $x_\phi=\sinh^2(\phi/2)$,
\begin{equation}
\begin{aligned}
V_\lambda(\phi)
&=-\frac{2}{L_3^2}(1+x_\phi)
\left[1+\lambda\bigl(x_\phi-\log(1+x_\phi)\bigr)\right],\\
\lambda&=\frac{1}{\log(1+a^2z_h^2)}.
\end{aligned}
\label{eq:hairypotential}
\end{equation}
Varying $az_h$ in this family varies a coupling of the potential. The scan below compares specified solutions in different theories, rather than different hair values at fixed potential. The expansion gives $V_\lambda''(0)L_3^2=-1$. At the BF bound the boundary source/response assignment also requires a boundary condition \cite{Henneaux:2002wm}; \emph{scalar-sourced} here refers to the bulk stress tensor and does not identify $a$ as a boundary source.
The geometry is asymptotically AdS$_3$, the scalar saturates the AdS$_3$ BF bound, and the fields and curvature invariants are regular outside the horizon for the family studied in Ref.~\cite{Priyadarshinee:2023hxf}. Scalar-hairy AdS$_3$ black holes and their relaxed asymptotics have also been studied extensively \cite{Henneaux:2002wm,Correa:2010hf,Ahn:2015qga}. In the limit $a\to0$,
\begin{equation}
A,\phi\to0,
\qquad
b(z)\to1-\frac{z^2}{z_h^2},
\end{equation}
so planar BTZ is recovered continuously.

Prescribe the same fixed spectator-circle tower used in the null test. For a massless minimally coupled scalar, the product-space masses are $|n|/R_0$; with the same continuum counting assumption the species scale is
\begin{equation}
m_n=\frac{|n|}{R_0},
\qquad
\Lambda_{\rm sp}
=\sqrt{\frac{M_3}{d_{\rm KK}R_0}}
=\mathrm{constant}.
\label{eq:hairyfixedspecies}
\end{equation}
In this test, the scalar is therefore not reinterpreted as a radion; it acts as a matter source that changes the local geometric scales. We define
\begin{align}
\Lambda_R&=\left(\frac{K_3}{12}\right)^{1/4},
&\Lambda_\phi&=|\nabla\phi|,
&\Lambda_A&=|\nabla A|,
\label{eq:hairygeomdefs}\\
\Lambda_{\rm geom}
&=\max\{\Lambda_R,\Lambda_\phi\}.
\end{align}
With $u=z/z_h$ and $\alpha=a z_h$,
\begin{align}
L_3\Lambda_\phi
&=u\sqrt{b}\,e^{-A}
\left|\frac{\dd\phi}{\dd u}\right|,
&
L_3\Lambda_A
&=u\sqrt{b}\,e^{-A}
\left|\frac{\dd A}{\dd u}\right|.
\label{eq:hairygradients}
\end{align}

Unlike the canonical scalar $\phi$, the radial lapse function $A$ is tied to the coordinate choice in \cref{eq:hairymetric}. Its gradient is displayed for comparison but is not used as an independent invariant entry in $\Lambda_{\rm geom}$. Since $\Lambda_A/\Lambda_\phi=az/\sqrt{1+a^2z^2}<1$ for $a,z>0$, removing it from the maximum does not change the reported crossings.

\begin{center}
\begin{minipage}{\columnwidth}
\centering
\includegraphics[width=\columnwidth]{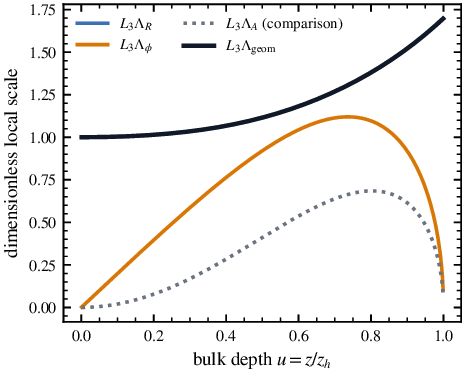}
\captionof{figure}{Components of the geometric benchmark for $a z_h=1$. The maximum of curvature and the scalar gradient defines the local resolution scale used in \cref{eq:hairyC}. The radial-lapse gradient is a coordinate-specific comparison and is everywhere smaller than the scalar gradient.}
\label{fig:hairyscales}
\end{minipage}
\end{center}

The exact curvature expression is given in \cref{app:hairycurvature}. Introducing the dimensionless fixed-circle hierarchy
\begin{equation}
\eta\equiv L_3\Lambda_{\rm sp},
\end{equation}
the local and complete-geodesic ratios are
\begin{equation}
\mathcal C_{\rm hair}(u)
=\frac{\eta}{L_3\Lambda_{\rm geom}(u)},
\qquad
\mathcal C_\gamma(u_*)
=\min_{0\le u\le u_*}
\mathcal C_{\rm hair}(u).
\label{eq:hairyC}
\end{equation}

The benchmark targets a unit-ratio crossing. The choice $\eta=1.30$
places it within the range of geometric scales covered by the
geodesics---the continuum count then fixes the combination
$(M_3L_3)/(d_{\rm KK}R_0/L_3)=\eta^2$ of the gravitational and
circle parameters. A discrete count needs $R_0/L_3$ as well. In
Sec.~\ref{sec:kkgeodesicloop} we choose $M_3L_3$ and $R_0/L_3$
separately so the massive modes can be integrated out along the
entire surface.

The interval-width map follows directly from the geodesic first integral,
\begin{equation}
\frac{\ell}{2z_h}
=\int_0^{u_*}\dd u\,
\frac{u e^{A(u)}}
{\sqrt{b(u)}\sqrt{u_*^2-u^2}}.
\label{eq:hairywidth}
\end{equation}
For $\eta=1.30$, the BTZ limit has $\mathcal C=1.30$ everywhere. Increasing scalar hair raises the curvature and gradient scales near the horizon. A horizon-skimming geodesic first reaches $\mathcal C_\gamma=1$ at
\begin{equation}
(a z_h)_{\rm crit}=0.64350.
\label{eq:hairyonset}
\end{equation}
For larger hair, let $u_{\rm EFT}=z_{\rm EFT}/z_h$ be the first crossing encountered from the boundary, equivalently the smallest positive solution of $\mathcal C_{\rm hair}=1$, and set $u_*=u_{\rm EFT}$ in \cref{eq:hairywidth}. Representative benchmark values are
\begin{equation}
\begin{array}{c|ccccc}
a z_h&0.7&1.0&1.5&2.0&3.0\\\hline
u_{\rm EFT}&0.9456&0.7306&0.4340&0.3093&0.1996\\
(\ell T)_{\rm EFT}&0.5649&0.3374&0.2330&0.2116&0.2117
\end{array}
\label{eq:hairybench}
\end{equation}
The mild flattening at large hair results from competition between the outward motion of $z_{\rm EFT}$ and the temperature normalization and is specific to this benchmark family.

\begin{figure*}[t]
\centering
\includegraphics[width=\textwidth]{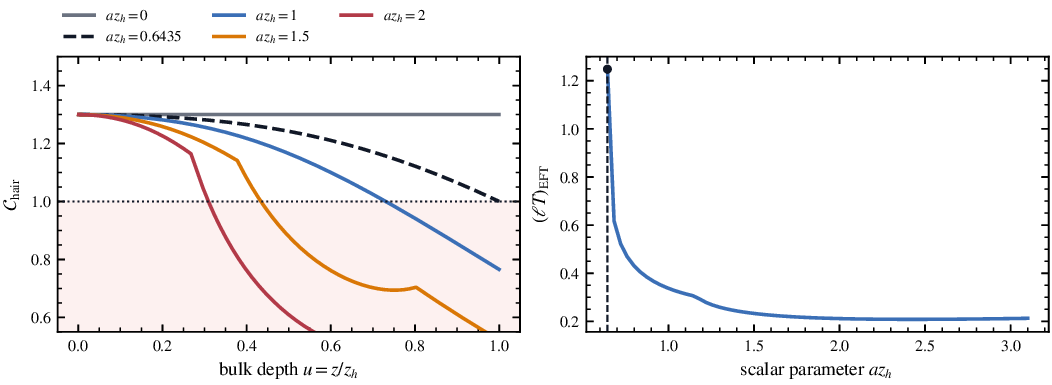}
\caption{Scalar-sourced lower-dimensional test with a fixed KK circle. The left panel shows a fixed species cutoff and a geometric scale that changes with depth. The relevant crossing of $\mathcal C_{\rm hair}=1$ is the first one reached from the boundary, including for nonmonotone profiles. The right panel shows the maximum interval passing the reference test for $\eta=L_3\Lambda_{\rm sp}=1.30$. The vertical marker locates the onset at $az_h=0.6435$. Its dot indicates the height of the first finite-width sample. The width grows logarithmically beyond the plot range as $u_{\rm EFT}\to1^-$. The scan changes the potential coupling in \cref{eq:hairypotential}.}
\label{fig:hairycontrol}
\end{figure*}

Comparison with BTZ isolates the effect of matter backreaction. Quintessence-like matter and a string cloud also modify the
finite-cavity phase structure of charged BTZ black holes
\cite{Rbah:2026asu}. With the KK spectrum held fixed, the scalar-sourced geometry introduces radial dependence into $\Lambda_{\rm geom}(z)$ and generates finite values of $z_{\rm EFT}$ and $\ell_{\rm EFT}$. The lower-dimensional criterion thus distinguishes the homogeneous BTZ background from a matter-supported deformation without identifying the scalar as a radion.

This construction is a conditional bottom-up stress test in which the geometry runs while the spectator-circle tower remains fixed. A complementary top-down AdS$_3$/CFT$_2$ realization would derive the scalar sector and the KK circle from a common higher-dimensional compactification.

The two lower-dimensional tests can be compared directly with the uplifted EMD example:
\begin{equation}
\begin{array}{c|cc}
&\Lambda_{\rm sp}&\Lambda_{\rm geom}\\\hline
\mathrm{BTZ}\times S^1&\mathrm{constant}&\mathrm{constant}\\
\text{scalar-sourced AdS}_3&\mathrm{constant}&\mathrm{running}\\
\text{uplifted EMD}&\mathrm{running}&\mathrm{running}
\end{array}
\label{eq:threecasecomparison}
\end{equation}
Fixed-radius BTZ shows that geodesic depth alone is insufficient to produce a radial species boundary. The scalar-sourced geometry provides the complementary positive test: a crossing appears even with a fixed tower once the local geometric scale runs. The EMD tower model combines both effects. The existence of a finite $\ell_{\rm EFT}$ is therefore tied to physical radial running of the scales entering $\mathcal C$, not to depth by itself.

\section{Generalized entropy, the Page-time proxy, and KK corrections}
\label{sec:quantumextension}

\subsection{KK resolution and generalized entropy}
\label{sec:KKcorrection}

Species-hierarchy control is assessed by the complete-surface ratio $\mathcal C=\Lambda_{\rm sp}/\Lambda_{\rm geom}$
introduced above; tower resolution requires a separate scale comparison. The
appropriate ratio is instead
\begin{equation}
\mathcal R_{\rm KK}(x)=\frac{\Lambda_{\rm geom}(x)}{m_{\rm KK}(x)}.
\label{eq:RKK}
\end{equation}
These two comparisons divide the local description into three regimes:
\begin{align}
\Lambda_{\rm geom}\ll m_{\rm KK}
&:\quad\text{zero-mode EFT},\nonumber\\
m_{\rm KK}\lesssim\Lambda_{\rm geom}\ll\Lambda_{\rm sp}
&:\quad\text{KK-complete EFT},\nonumber\\
\Lambda_{\rm geom}\gtrsim\Lambda_{\rm sp}
&:\quad\text{species-limited EFT}.
\label{eq:localEFTregimes}
\end{align}
When the intermediate hierarchy holds, quantum entropy must include the tower;
the gravitational derivative expansion can nevertheless remain controlled, so
resolution of the KK modes alone does not imply gravitational breakdown \cite{Faulkner:2013ana,Engelhardt:2014gca,BentoMelo:2025}.
We write the reduced generalized entropy for a factorized quadratic KK sector
as
\begin{equation}
\begin{aligned}
S_{\rm gen}[X]={}&\frac{A(X)}{4G_{\rm ren}}
+S_{\rm bulk}^{(0)}(\Sigma_X)\\
&+\Delta S_{\rm bulk}^{\rm KK}(\Sigma_X)
+S_{\rm local}^{\rm match}+\cdots .
\end{aligned}
\label{eq:genKK}
\end{equation}
A replica effective action encodes its one-loop tower contribution:
\begin{equation}
\begin{aligned}
\Delta S_{\rm KK}[X]
&=\left.(n\partial_n-1)W_n^{\rm KK}[X]\right|_{n=1},\\
W_n^{\rm KK}
&=\frac12\sum_{k\ne0}w_k\log\det\mathcal O_{k,n}.
\end{aligned}
\label{eq:replicatower}
\end{equation}
Renormalization and matching enter through $S_{\rm local}^{\rm match}$, which must accompany the
determinants; constrained and edge sectors require separate treatment for
gauge and gravitational fields \cite{FursaevSolodukhin:1995,Solodukhin:2011,Donnelly:2015hxa}.
Sec.~\ref{sec:reduction} establishes a classical, profile-by-profile reduction identity.
That identity fixes none of the quantum determinants. A matched state,
regulator, and complete field content are required for equality between the
higher-dimensional and KK-complete reduced generalized entropies; the
classical identity alone supplies no such equality.

The assumed state count fixes the unit-normalized species loop-counting
parameter in the conditional $D=4$, $p=5$ tower model; the resulting algebraic
relation involves only the complete-surface ratio of the species and geometric
scales:
\begin{equation}
\widehat\epsilon_{\rm tower}(x)
=\left[\mathcal C(x)\right]^{-7}.
\label{eq:epsilonCgeneral}
\end{equation}
The normalization omits the spectrum-dependent physical coefficient. At $\widehat\epsilon_{\rm tower}=1$,
the counting parameter reaches its reference value; an actual one-loop entropy
correction has yet to be evaluated.

The loop parameter is local. For either continuum model in $D=4$,
we evaluate the count at the geometric resolution scale---this
fixes the unit-normalized loop parameter in terms of the ratio of
the species cutoff to the geometric scale,
\begin{equation}
\widehat\epsilon_{{\rm tower},p}(x)
=\frac{\Lambda_{\rm geom}(x)^2N_p(\Lambda_{\rm geom},x)}{M_4^2}
=\left[\mathcal C_p(x)\right]^{-(p+2)} .
\label{eq:epsilonCcount}
\end{equation}
The Weyl exponent is $9$, and the five-dimensional exponent is $7$.
A one-loop entropy calculation also needs the spectrum-dependent
matching coefficients.

\subsection{Leading EMD Page time and near-horizon control}
\label{sec:pagecurve}

The stationary two-sided geometry is coupled to an auxiliary bath. The
torus supplies the finite planar factor $V_2$ in $S_{\rm BH}$. A late-time
island branch is assumed.

A reduced bath needs a transverse gap. If the radiation sector comes
from dimensional reduction, the first transverse gap must satisfy
$m_{\rm tr}\gg T,|\omega|$ over the frequencies $\omega$ that dominate
the radiation---all energies here refer to bath time. The retained
zero modes and their coupling must realize the conformal sector.

We model the radiation by a $1+1$-dimensional CFT
with central charge $c_{\rm rad}$; together with the assumed island branch, this specifies the
leading entropy branches used in standard island calculations \cite{HartmanMaldacena:2013,Penington:2019npb,Almheiri:2019psf,Hashimoto:2020cas,Yu:2021cgi,Lu:2021gmv}:
\begin{align}
S_{\rm no}^{(0)}(t)&=\frac{2\pi c_{\rm rad}T}{3}\,t,
\label{eq:Pageno}\\
S_{\rm is}^{(0)}&=2S_{\rm BH}.
\label{eq:Pageisland}
\end{align}
Equating these branches and substituting the EMD thermodynamic data gives
\begin{align}
t_{\rm Page}^{(0)}
&=\frac{3S_{\rm BH}}{\pi c_{\rm rad}T},
\label{eq:tPageUniversal}\\
&=\frac{V_2(r_h+q)}{c_{\rm rad}G_4g^2},
\label{eq:tPageEMD}
\end{align}
with the temperature and area density taken from Eqs.~\eqref{eq:T} and \eqref{eq:smu}. The
corresponding Page-time ratio obeys
\begin{equation}
\frac{t_{\rm Page}^{(0)}(q)}{t_{\rm Page}^{(0)}(0)}
=1+\frac{q}{r_h}
\label{eq:tPageRatio}
\end{equation}
when $r_h$, $g$, $G_4$, $V_2$, and $c_{\rm rad}$ are held fixed. At fixed $T$
and the same $g$, $G_4$, $V_2$, and $c_{\rm rad}$, the ratio to the neutral
brane is $\sqrt{1+q/r_h}$, with $r_h$ evaluated on the charged solution.
The two entropy branches enter as assumptions. The EMD generalized entropy has not been
extremized to derive a Page curve; the radiation central charge is kept
distinct from the number of gravitational species throughout this conditional
thermodynamic construction.

An exterior endpoint $r_a=r_h(1+\delta_a)$, with $0<\delta_a\ll1$, supplies a proxy for the assumed
late-time QES location. The sampled EMD profiles attain their exterior minimum
at the horizon; evaluating the scales there therefore determines the
near-horizon proxy, up to the stated correction in the endpoint displacement:
\begin{equation}
\begin{aligned}
\mathcal C_{\rm QES}^{\rm proxy}
&=\mathcal C(r_h^+)+\mathcal O(\delta_a),\\
\mathcal R_{\rm KK,QES}^{\rm proxy}
&=\frac{\Lambda_{\rm geom}(r_h)}{m_{\rm KK}(r_h)}.
\end{aligned}
\label{eq:CQES}
\end{equation}
For $M_4/g=30$, $\kappa=1/2$, and $C_5=1$ in the five-dimensional equal-weight reference benchmark,
the crossing of $\mathcal C_{\rm QES}^{\rm proxy}=1$ in the limit $\delta_a\to0^+$ occurs at
\begin{equation}
\left.\frac{q}{r_h}\right|_{\rm proxy,sp}\simeq0.95145.
\label{eq:qPageSp}
\end{equation}
For example, evaluating the proxy at $r_a=1.01r_h$ moves the crossing to $q/r_h\simeq0.97673$ with the same parameters. At $q=0$, the inverse-radius estimate gives
$\mathcal R_{\rm KK,QES}\simeq 2.21$.
The first massive spin-2 mode has $m_1L=\sqrt{7}/2\simeq1.323$,
above the horizon resolution scale
$\Lambda_{\rm geom}(r_h)L\simeq1.107$
\cite{NilssonPadellaroPope:2019}. The geometric scale lies
below the species cutoff by only the order-one factor $\mathcal C_{\rm QES}=1.4554$, so the reference
point has no parametrically large separation between these scales. Sampling
the same horizon value fixes agreement with the horizon-skimming RT threshold;
no independent QES calculation enters that comparison. The full quantum
entanglement wedge remains unchecked.

The Weyl proxy also samples the horizon. At the same hierarchy its
crossing is at $q/r_h\simeq1.30975$ in the horizon limit and moves to
$1.34702$ at $r_a=1.01r_h$---at zero charge the horizon ratio to the
geometric scale is about $1.447$.

\begin{figure*}[t]
\centering
\makebox[.48\textwidth]{\small Near-horizon QES proxy}\hfill
\makebox[.48\textwidth]{\small Formal Page time}\par\smallskip
\includegraphics[width=\textwidth]{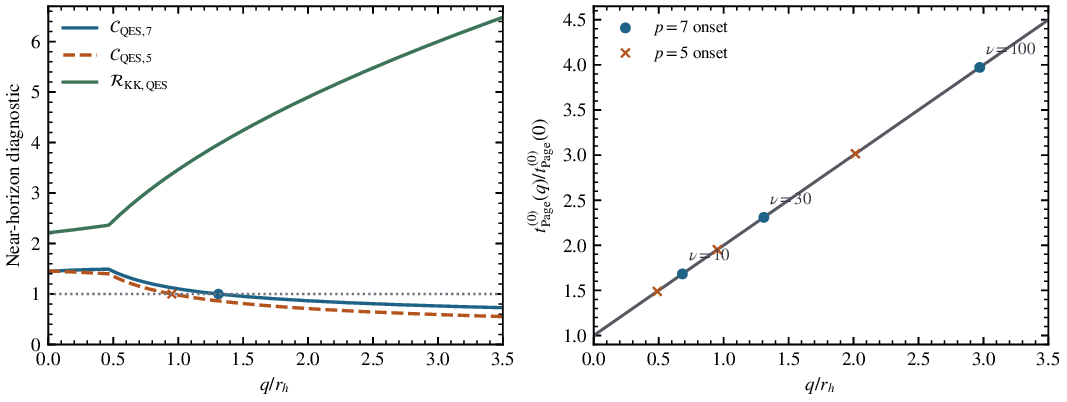}
\caption{The left panel shows $\mathcal C_{\rm QES}$ and $\mathcal R_{\rm KK,QES}$ evaluated in the horizon limit of the proxy at $M_4/g=30$. The green curve uses the inverse-radius estimate for the KK gap. In the right panel, the three $M_4/g$ values label markers at the corresponding unit-ratio onset charges on the formal Page-time curve $1+q/r_h$ at fixed $r_h$---circles give the seven-dimensional onsets and crosses give the five-dimensional estimates.}
\label{fig:PageQEScontrol}
\end{figure*}

\subsection{A calculable KK threshold contribution to holographic mutual information}
\label{sec:kkgeodesicloop}

The KK spectrum is fixed throughout. The local threshold---with the AdS
reference contribution subtracted---vanishes on BTZ geodesics, but scalar
backreaction changes the curvature sampled by the surface and gives a
nonzero first-order shift of the mutual-information transition.

This calculation uses a separate hierarchy. The choice
$L_3\Lambda_{\rm sp}=1.30$ in Sec.~\ref{sec:hairy3d} puts a unit-ratio
crossing within reach of the geodesics---the present calculation
requires $\Lambda_{\rm geom}\ll m_1\ll\Lambda_{\rm sp}$ along each geodesic
to justify the curvature-squared expansion.

The scalar-deformed AdS$_3$ geometry of Sec.~\ref{sec:hairy3d} permits an explicit
calculation of the KK contribution to geodesic entropy and of the resulting
first-order displacement of the transition defined by the classical area
functional. We take a spectator circle of fixed radius $R_0$ and a minimally
coupled real scalar as a probe of the four-dimensional product geometry.
The massive modes have spectrum $m_n=|n|/R_0$. When $\Lambda_{\rm geom}\ll m_1$,
the scalar heat kernel gives the one-loop curvature-squared term
\cite{Vassilevich:2003xt},
\begin{equation}
 W^{(1)}_{n,R^2}=-\frac{1}{16\pi m_n}
 \int d^3x\sqrt g\,a_2+O(m_n^{-3}),
 \label{eq:kkoneModeW}
\end{equation}
whose coefficient, after use of three-dimensional curvature identities and
omission of a total derivative, is
\begin{equation}
 a_2=\frac{R_{\mu\nu}R^{\mu\nu}}{60}
      +\frac{R^2}{120}.
 \label{eq:kkoneModea2}
\end{equation}
Lower-derivative terms renormalize the cosmological and Einstein couplings.
Each positive level contributes two real fields because the sum includes both
signs of KK momentum, and a sharp truncation at
$N=\lfloor\Lambda_{\rm sp}R_0\rfloor$ gives
\begin{equation}
 W^{(1)}_{{\rm KK},R^2}=-\frac{R_0 H_N}{8\pi}
 \int d^3x\sqrt g\left(
 \frac{R_{\mu\nu}R^{\mu\nu}}{60}
 +\frac{R^2}{120}\right),
 \label{eq:kkR2action}
\end{equation}
where $H_N=\sum_{n=1}^{N}n^{-1}$. The finite curvature-squared coefficients are
those generated by this determinant. We set any additional finite coupling
in the same curvature basis to zero at the matching scale and evaluate the
numerical shift on the fixed background with this prescription
\cite{Michinobu:2026}.

In the replica calculation, the two curvature invariants give surface terms
\cite{FursaevPatrushevSolodukhin:2013,Dong:2013qoa}. The second fundamental
forms vanish on a geodesic. In three bulk dimensions this leaves an integral
of the scalar curvature and the normal trace of the Ricci tensor, with the
coefficient inherited from the one-loop effective action,
\begin{equation}
 S_{{\rm KK},R^2}^{(1)}[\gamma]
 =\frac{R_0H_N}{120}\int_\gamma ds\,
 (R+R_{aa}) .
 \label{eq:KKentropya2}
\end{equation}
The two orthonormal normals to the Euclidean geodesic define the Ricci trace
$R_{aa}$. We subtract the locally AdS$_3$ entropy contribution per unit
length of the geodesic and express the Einstein term at the reference
AdS$_3$ normalization, which gives the matched correction
\begin{equation}
 \Delta S_{{\rm KK},R^2}^{(1)}[\gamma]
 =\frac{R_0H_N}{120}\int_\gamma ds\left(
 R+R_{aa}+\frac{10}{L_3^2}\right).
 \label{eq:KKentropysub}
\end{equation}
In BTZ, $R=-6/L_3^2$ and $R_{aa}=-4/L_3^2$ make the integrand in
\eqref{eq:KKentropysub} vanish. The reference subtraction fixes the
coefficient of the term proportional to the AdS$_3$ geodesic length, and
independent finite curvature-squared couplings would change the entropy
in the scalar-deformed geometry and hence shift the transition.

When the scalar backreacts, geodesic depth matters. The Einstein equations
give $R_{\mu\nu}=\frac12\partial_\mu\phi\partial_\nu\phi+Vg_{\mu\nu}$, and a
geodesic with turning point $u_*=z_*/z_h$ has squared radial unit-tangent
component $1-u^2/u_*^2$, so the normal projection of the Ricci tensor
yields the curvature combination
\begin{equation}
 R+R_{aa}=5V(\phi)
 +\frac{(\nabla\phi)^2}{2}
 \left(1+\frac{u^2}{u_*^2}\right).
 \label{eq:KKhairycurv}
\end{equation}
The radial profiles of Sec.~\ref{sec:hairy3d} yield
\begin{equation}
 L_3^2(\nabla\phi)^2
 =4\alpha^2u^2b(u)(1+\alpha^2u^2),
 \qquad \alpha=az_h.
 \label{eq:KKhairygrad}
\end{equation}
We change variables to $u=u_*\sin\theta$ to express the dimensionless
surface functional on a fixed angular domain,
\begin{align}
 \mathcal J(\alpha,u_*)&=2\int_0^{\pi/2}
 \frac{d\theta\,e^{A(u)}}{\sin\theta\sqrt{b(u)}}
 \biggl[10+5L_3^2V\nonumber\\
 &\hspace{14mm}+\frac{L_3^2(\nabla\phi)^2}{2}
 \bigl(1+\sin^2\theta\bigr)\biggr].
 \label{eq:KKsurfaceJ}
\end{align}
With $u=u_*\sin\theta$ in the integrand, the matched interval contribution
becomes
\begin{equation}
\Delta S_{{\rm KK},R^2}^{(1)}(\ell)
 =\frac{R_0}{L_3}\frac{H_N}{120}
 \mathcal J[\alpha,u_*(\ell)] .
 \label{eq:KKentropyell}
\end{equation}
Removing the deformation makes this term vanish. At finite deformation
its value depends on the turning point, and the expansion used to obtain
it requires the heavy-mode hierarchy along the full geodesic.

We use the classical branch difference
\[
 F^{(0)}(s)=\frac{2\mathcal L(\ell)-\mathcal L(s)-\mathcal L(2\ell+s)}{4G_3},
\]
with $\mathcal L$ the classical geodesic length. The physical classical
mutual information is the positive part $\max\{0,F^{(0)}(s)\}$, and the
crossing between the two saddles occurs at $F^{(0)}(s_c^{(0)})=0$.
The direct local contribution to the first-order shift comes from expanding
the unclipped difference about this root and evaluating the local KK entropy correction on the classical
geodesics that enter the two competing branches,
\begin{align}
 \delta s_c^{R^2}
 &=-\frac{\Delta I_{R^2}^{(1)}}{\partial_s F^{(0)}(s_c^{(0)})},
 \label{eq:KKshiftMI}\\
 \Delta I_{R^2}^{(1)}
 &=2\Delta S_{R^2}^{(1)}(\ell)
 -\Delta S_{R^2}^{(1)}(s_c^{(0)})\nonumber\\
 &\quad-\Delta S_{R^2}^{(1)}(2\ell+s_c^{(0)}).
 \label{eq:KKIshift}
\end{align}
Inserting $d\mathcal L/dw=L_3/z_*(w)$ into the derivative gives
\begin{equation}
\delta s_c^{R^2}=
 \frac{4G_3\,\Delta I_{R^2}^{(1)}/L_3}
 {z_*^{-1}(s_c^{(0)})
 +z_*^{-1}(2\ell+s_c^{(0)})}.
 \label{eq:KKMIshiftExplicit}
\end{equation}
The embedding used here is the classical one, since the stationarity of
the leading area functional removes the contribution linear in the
displacement of the extremal surface.
The full order-$c^0$ correction also includes bulk entanglement and
the area change from the corrected metric \cite{Faulkner:2013ana}.

We count both signs of KK momentum. The choice $L_3=z_h=1$, $az_h=1$,
$M_3L_3=10^3$, and $R_0/L_3=0.10$ gives $m_1L_3=10$,
$L_3\Lambda_{\rm sp}=\sqrt{5000}$, and $N=7$ positive levels ($14$ real massive modes), so the lightest massive mode
lies well above the geometric scales encountered along the connected
geodesics of the benchmark. At $\ell T=0.15$, the classical crossing
lies at $s_c^{(0)}/\ell\simeq0.416627$, and direct quadrature of
\eqref{eq:KKsurfaceJ} gives the first-order corrections
\begin{equation}
\Delta I_{R^2}^{(1)}\simeq0.0226561,
 \qquad
 \delta(s_c/\ell)_{R^2}\simeq6.40\times10^{-7}.
 \label{eq:KKmiNumerics}
\end{equation}
For the deepest connected geodesic, the turning point is at
$z_*/z_h\simeq0.77124$, the maximum geometric scale satisfies
$L_3\Lambda_{\rm geom}\simeq1.35\ll m_1L_3=10$, and the control ratio
over the full surface is approximately $\mathcal C_\gamma\simeq52.6$.

\begin{figure*}[t]
\centering
\includegraphics[width=\textwidth]{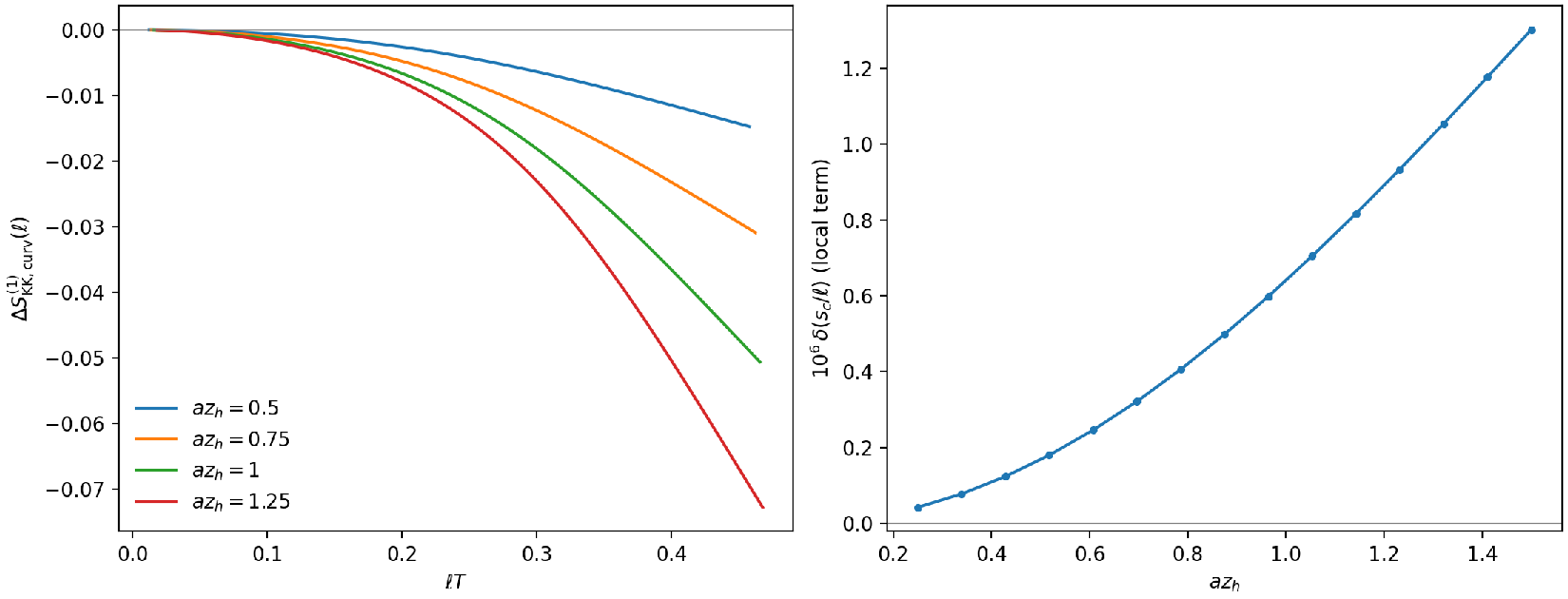}
\caption{A local one-loop KK curvature threshold in the scalar-sourced AdS$_3$ test, for $M_3L_3=10^3$ and $R_0/L_3=0.10$. The left panel shows the AdS-reference-subtracted curvature contribution to an interval entropy. The right panel shows its first-order contribution to the critical mutual-information separation at $\ell T=0.15$. The scan changes the scalar potential coupling as described in Sec.~\ref{sec:hairy3d}.}
\label{fig:KKhairyFirstOrder}
\end{figure*}

The BTZ cancellation concerns the local term. At fixed KK spectrum, the
scalar-deformed geometry gives a nonzero first-order shift from the
Wilsonian curvature-squared correction in a region where the whole
surface satisfies the heavy-KK and species hierarchies. Full
generalized-entropy matching requires the nonlocal tower contributions
and the complete field content of the compactification.

The KK dimensions in \cref{eq:CFTcontrolBTZ} also enter the boundary
mutual information between two separated intervals on the thermal line.
The replica formula uses four twist fields. When the intervals have
common length $\ell$ and separation $s$, their thermal cross-ratio is
$x=[\sinh(\pi T\ell)/\sinh(\pi T(\ell+s))]^2$. At small $x$, the
operator product expansion contains neutral products of scalar KK primaries
on distinct replicas that have total dimension $2\Delta_k$ and contribute
at order $c^0$ with cross-ratio dependence $x^{2\Delta_k}$
\cite{CalabreseCardyTonni:2011,Faulkner:2013ana,AgonFaulkner:2016}.
The choice $R_0/L_3=0.10$ fixes the first massive dimension to
$\Delta_1=1+\sqrt{101}$. The two real modes at that level enter at order
$x^{2\Delta_1}$, with $2\Delta_1\simeq22.10$, and the massless probe in
standard quantization contributes at order $x^4$. The massive exchange
probes correlations between separated regions and survives the BTZ
reference subtraction. The displacement in \cref{eq:KKmiNumerics} is
computed instead from the local curvature term on the scalar-deformed
geometry, evaluated on the classical geodesics at the crossing of the
connected and disconnected saddles.

The loop term is suppressed at large central charge. Comparing
the classical $O(c)$ entropy with an absolute $O(c^0)$ correction
gives a relative factor of $1/c$---at fixed tower matching
data the shift in \cref{eq:KKshiftMI} scales as $1/c$ as well.
For $k=1$ ABJM the stress-tensor normalization obeys
$C_T\propto N_{\rm ABJM}^{3/2}$. A bulk-loop contribution of
absolute order $O(C_T^0)$ would accordingly be of relative order
$1/C_T\sim N_{\rm ABJM}^{-3/2}$ in that dual
\cite{BinderChesterPufu:2020}. The shift computed here pertains
to the AdS$_3$/CFT$_2$ benchmark.

\section{Discussion and outlook}
\label{sec:discussion}

The complete-surface hierarchy domain for holographic entropy follows
from specified compactification or tower data through the map
\begin{equation}
\boxed{
\begin{aligned}
m_{\rm KK}(r)
&\longrightarrow N(\Lambda,r)
\longrightarrow \Lambda_{\rm sp}(r)
\longrightarrow
\inf_{x\in\gamma_A}
\frac{\Lambda_{\rm sp}}{\Lambda_{\rm geom}}\\
&\longrightarrow r_{\rm EFT}
\longrightarrow \ell_{\rm EFT}
\end{aligned}}
\label{eq:originalmap}
\end{equation}
which compares the local species and geometric scales over the whole
surface and converts the bulk crossing to a boundary interval scale.
Larger regions reach deeper into the bulk. On the surface,
$\Lambda_{\rm geom}\gtrsim\Lambda_{\rm sp}$ marks loss of the hierarchy.
With the radius fixed in BTZ$\times S^1$, increasing the boundary interval
moves the geodesic toward the horizon at constant tower and curvature
scales.

The uplifted EMD example assumes a tower model. In the five-dimensional model,
as the scalar enlarges the five-dimensional internal sector, the Einstein-frame mass estimate decreases
and the self-consistent species scale falls with it, which lowers the cutoff
of the four-dimensional description. The local curvature, scalar gradients,
warp gradients, and electric field set the required resolution, and comparison
with the species scale gives the radial profile $\mathcal C(r)$ for evaluation
over complete RT surfaces and on the assumed exterior near-horizon island
proxy. With $M_4/g=30$, $\kappa=1/2$, and $C_5=1$, the horizon-skimming
surface reaches the unit ratio at $q/r_h\simeq0.95145$, and the
mutual-information configuration at $\ell T=0.15$ passes the same test up
to $q/r_h\simeq1.25175$.

The Weyl crossings occur at higher charge. At the same hierarchy
the horizon-skimming surface reaches the unit ratio at
$q/r_h\simeq1.30975$ and the mutual-information boundary lies at
$q/r_h\simeq1.73814$---both tests use the geometry of the same EMD
solution. At $q=0$ the ABJM spin-2 spectrum gives a discrete check
within that sector.

The classical identity holds before extremization. For static symmetric surfaces that wrap
the compact space, the Einstein-frame Weyl factor cancels the volume
modulus on each trial profile, so reduction leaves the classical entropy
functional equal to its higher-dimensional counterpart. Once
$\Lambda_{\rm geom}$ reaches the KK gap within the species hierarchy, the
matched semiclassical description retains the resolved tower explicitly
in the generalized entropy. The distinction agrees with analyses of the
double EFT expansion and species bounds from amplitudes and explicit
tower loops
\cite{CaronHuotLi:2025,BentoMelo:2025,CalderonCastellanoHerraez:2025}.

The probe tower generates a local curvature-squared term. Its
reference-subtracted entropy vanishes along BTZ geodesics, but in
scalar-deformed AdS$_3$ it varies with the geodesic turning point even
though the spectrum on the fixed circle is unchanged. This dependence
gives the first-order shift in \cref{eq:KKmiNumerics}, where the heavy-mode
and species hierarchies hold over the complete surface.

The island location enters as an assumption. In the five-dimensional benchmark, the
exterior near-horizon proxy gives $\mathcal R_{\rm KK,QES}>1$ at zero charge with the inverse-radius gap estimate and
passes the unit-ratio test up to $q/r_h=0.95145$, so the crossing tests the
assumed branch locally. With the stationary-bath entropy branches
imposed, the EMD thermodynamic quantities yield
$t_{\rm Page}^{(0)}(q)/t_{\rm Page}^{(0)}(0)=1+q/r_h$ when $r_h$, $g$,
$G_4$, $V_2$, and $c_{\rm rad}$ are held fixed.

The numerical boundaries are benchmark dependent. Their locations reflect
the assumed spectrum, the KK-gap normalization, the degeneracy encoded in
$C_5$, the hierarchy $M_4/g$, and the operator-dependent Wilsonian matching
coefficients of the local geometric invariants. We use equal invariant
weights in \cref{eq:Lgeomgeneral}. The deformation in
\cref{eq:LgeomWeighted,eq:CmatchingBounds} shows how microscopic reweighting
can shift the crossing, with the same prescription for evaluating the
ratio over the complete surface for a specified tower. The warped-$S^7$
spectrum determines whether the assumed $p=5$ counting regime applies and
fixes its effective exponents and thresholds. Local higher-derivative
terms enhanced by a KK tower can depend on the matching scheme, even
though the parametric reduction of the gravitational cutoff for a dense
tower persists \cite{Bedroya:2024,Michinobu:2026}. For specified inputs,
the construction converts the local KK masses to Einstein frame,
distinguishes the zero-mode, KK-complete, and species-limited regimes, and
maps the bulk control profile to boundary observables using complete
surfaces.

Microscopic matching requires the light spectrum. The warped-$S^7$ KK
spectrum along the EMD flow must supply the light modes and their
degeneracies, from which the effective counting exponent and the matching
data $\kappa$ and $C_5$ can be determined. The replica determinants would
then fix the tower contribution to generalized entropy alongside the
gauge, graviton, edge-mode, and local counterterm contributions. An
explicit QES extremization with bath boundary conditions inherited from
the eleven-dimensional compactification would complete a top-down
Page-curve calculation and test the surface-dependent species criterion
beyond two derivatives.

\appendix

\section{Strip regularization and UV subtraction}
\label{app:stripnumerics}

The strip-width and area integrals have an integrable square-root singularity at $r=r_*$. For numerical evaluation we use
\begin{equation}
r=\frac{r_*}{1-y^2},
\qquad 0\le y<1.
\label{eq:tipsub}
\end{equation}
Near the tip,
\begin{equation}
\alpha_*
\equiv\frac{r_*P_*'}{P_*}
=2-\frac{3q}{2(r_*+q)}>0,
\label{eq:alphastar}
\end{equation}
which yields finite transformed limits. At large $r$, the area integrand approaches $1/g$, so
\begin{equation}
\frac{\mathcal A}{L_y}
=\frac{2r_{\max}}{g}
+\mathcal A_{\rm fin}
+\cO(r_{\max}^{-1}).
\label{eq:areadiv}
\end{equation}
We define
\begin{equation}
\frac{\mathcal A_{\rm ren}}{L_y}
=\lim_{r_{\max}\to\infty}
\left(
\frac{\mathcal A}{L_y}
-\frac{2r_{\max}}{g}
\right).
\label{eq:Aren}
\end{equation}
The absolute finite constant is scheme-dependent, whereas differences and mutual information evaluated in a fixed scheme are physical.

For the reported EMD parameter values, the transformed finite integrals were evaluated with Gauss--Legendre quadrature, and the width inversion, area-equality condition, and cutoff crossings were solved by bracketing. Increasing the quadrature order from $512$ to $1024$ preserves the quoted digits of the mutual-information crossing. At $\ell T=0.15$ and $q/r_h=1.25175266$ in the five-dimensional calculation, one finds $s_c/\ell=0.51813444$ and $r_*(2\ell+s_c)/r_h=1.11691754$. The exterior control ratio was also sampled on a logarithmic radial grid extending to $r/r_h=10^6$; for the reported horizon benchmarks its minimum occurs at the horizon. This numerical minimum is observed for the sampled parameter values.

The Weyl crossing converges at the same order. At the
seven-dimensional threshold the same quadrature gives
$s_c/\ell=0.50862448$ and $r_*(2\ell+s_c)/r_h=1.11345043$---the
exterior grid and its asymptotic value also confirm the horizon
minima for the Weyl onset profiles.

\section{Curvature invariant for the EMD geometry}
\label{app:curvature}

Write the metric as
\begin{equation}
\dd s^2
=-e^{2U}\dd t^2
+e^{2V}\dd r^2
+e^{2W}(\dd x^2+\dd y^2),
\label{eq:UVWmetric}
\end{equation}
with
\begin{align}
U&=-\frac34\log h+\frac12\log f,
&
V&=\frac34\log h-\frac12\log f,
\nonumber\\
W&=\log r+\frac34\log h.
\label{eq:UVW}
\end{align}
Let a dot denote a proper-radial derivative, $\dot X=e^{-V}X'$. The independent orthonormal sectional curvatures are
\begin{align}
k_{01}&=-(\ddot U+\dot U^2),
&
k_{0x}&=-\dot U\dot W,
\nonumber\\
k_{1x}&=-(\ddot W+\dot W^2),
&
k_{xy}&=-\dot W^2.
\label{eq:sectionals}
\end{align}
Planar symmetry gives
\begin{equation}
R_{\mu\nu\rho\sigma}R^{\mu\nu\rho\sigma}
=
4\left(
k_{01}^2
+2k_{0x}^2
+2k_{1x}^2
+k_{xy}^2
\right).
\label{eq:Ksectional}
\end{equation}
Evaluating the first and second derivatives analytically recovers $24g^4$ in the pure AdS limit. Writing $Q=q/r_h$, the exterior horizon limits for reproducing the benchmark are
\begin{align}
\frac{K(r_h)}{g^4}
&=\frac{9(16+8Q+5Q^2)}{4(1+Q)},\\
\frac{\Lambda_F(r_h)}{g}
&=\sqrt{\frac{3Q}{\sqrt{1+Q}}},
\qquad
\Lambda_\varphi(r_h)=\Lambda_A(r_h)=0 .
\label{eq:horizonChecks}
\end{align}
At the three reported onset charges for the five-dimensional count the electric entry dominates. Equating it to the assumed species scale gives the scalar root equation
\begin{equation}
\frac{3Q}{(1+Q)^{1/7}}
=\left(\frac{\nu^2\kappa^5}{C_5}\right)^{2/7},
\label{eq:horizonRoot}
\end{equation}
which yields the five-dimensional thresholds in \cref{tab:chargedSpecies}.

The electric scale also sets the Weyl onset. Equating its square
to the squared Weyl cutoff at the horizon gives the equation
below---the root is the charge at which the seven-dimensional
reference ratio is unity,
\begin{equation}
\frac{3Q}{\sqrt{1+Q}}
=\left[\frac{\nu^2}{2^7C_7\mathcal V_7(1+Q)}\right]^{2/9}.
\label{eq:horizonRootWeyl}
\end{equation}

\section{BTZ geodesic derivation}
\label{app:btzderivation}

At fixed time, parameterize the geodesic by $x=x(z)$. Its length is
\begin{equation}
\mathcal L
=L_3\int\frac{\dd z}{z}
\sqrt{\frac1f+x'^2}.
\label{eq:btzL}
\end{equation}
Translation invariance along $x$ gives
\begin{equation}
\frac{x'}
{z\sqrt{f^{-1}+x'^2}}
=\frac1{z_*}.
\end{equation}
Solving,
\begin{equation}
\frac{\dd x}{\dd z}
=
\frac{z}
{\sqrt{f(z)}\sqrt{z_*^2-z^2}}.
\end{equation}
For $f=1-z^2/z_h^2$,
\begin{equation}
\frac\ell2
=
\int_0^{z_*}
\frac{z\,\dd z}
{\sqrt{1-z^2/z_h^2}\sqrt{z_*^2-z^2}}
=
z_h\operatorname{arctanh}
\left(\frac{z_*}{z_h}\right),
\end{equation}
which reproduces \cref{eq:btzturn}. The regulated length is
\begin{equation}
\begin{aligned}
\mathcal L
&=
2L_3\log\left[
\frac{2z_h}{\epsilon}
\frac{z_*}{\sqrt{z_h^2-z_*^2}}
\right]\\
&=
2L_3\log\left[
\frac{\beta}{\pi\epsilon}
\sinh\left(
\frac{\pi\ell}{\beta}
\right)
\right].
\end{aligned}
\end{equation}
Using $c=3L_3/(2G_3)$ reproduces \cref{eq:btzentropy}.

\section{\texorpdfstring{Curvature scale for the scalar-sourced AdS$_3$ geometry}{Curvature scale for the scalar-sourced AdS3 geometry}}
\label{app:hairycurvature}

For
\begin{equation}
\dd s_3^2
=
\frac{L_3^2}{z^2}
\left[
-b(z)\dd t^2
+\frac{e^{2A(z)}}{b(z)}\dd z^2
+\dd x^2
\right],
\end{equation}
the Ricci scalar is
\begin{equation}
R_3
=
\frac{e^{-2A}}{L_3^2}
\left[
z^2A'b'
-z^2b''
-4zbA'
+4zb'
-6b
\right].
\label{eq:hairyRicci}
\end{equation}
In three dimensions, $K_3=4R_{\mu\nu}R^{\mu\nu}-R_3^2$. Direct evaluation gives
\begin{widetext}
\begin{align}
K_3
=
\frac{e^{-4A}}{L_3^4}
\Big[{}
&z^4A'^2b'^2
-2z^4A'b'b''
+z^4b''^2
-4z^3bA'^2b'
+4z^3bA'b''
+4z^3A'b'^2
-4z^3b'b''
\nonumber\\
&+8z^2b^2A'^2
-16z^2bA'b'
+4z^2bb''
+6z^2b'^2
+16zb^2A'
-16zbb'
+12b^2
\Big].
\label{eq:hairyKexact}
\end{align}
\end{widetext}
For $A=0$ and $b=1-z^2/z_h^2$, this reduces to $K_3=12/L_3^4$, as required for locally AdS$_3$ BTZ.

\ifpdf\else
  \providecommand{\Eprint}[2]{#2}
\fi
\bibliographystyle{apsrev4-2}
\bibliography{references}

\end{document}